\documentclass[11pt,a4paper]{amsart} \usepackage{color}
\usepackage[T1]{fontenc} \usepackage{lmodern}
\usepackage[margin=27mm]{geometry}
\usepackage{amsmath,amssymb,amsthm,mathtools,booktabs}
\usepackage[hidelinks]{hyperref} 
\newcommand{\R}{\mathbb R} \newcommand{\dd}{\,\mathrm d}
\newcommand{\J}{\mathcal J} \newcommand{\Lloc}{\mathcal L}
\theoremstyle{definition} \newtheorem{theorem}{Theorem}[section]
\theoremstyle{plain} \newtheorem{lemma}[theorem]{Lemma}
 \theoremstyle{remark}
 \numberwithin{equation}{section}
\title[Ground state energy of the DKH2 Hamiltonian]{The onset of
  negative ground state energies in the second-order
  Douglas--Kroll--He{\ss} Hamiltonian} \author{Heinz Siedentop}
\address{Mathematisches Institut\\ Ludwig-Maximilians-Universit\"at
  M\"unchen\\ Theresienstra\ss e 39\\ 80333 M\"unchen}
\email{h.s@lmu.de}
\thanks{The author acknowledges support from the
  Deutsche Forschungsgemeinschaft (DFG), TRR 352, grant 470903074. He
  used OpenAI's ChatGPT, Anthropic's Claude, and Google's Gemini for
  mathematical discussions, the development and checking of arguments,
  and assistance in preparing the manuscript. The author takes full
  responsibility for the final text and proofs.}
\date{19 December 2026}
\begin{document}
\begin{abstract}
  Finite-basis calculations for hydrogen-like ions show a rapid
  decrease of the second-order Douglas--Kroll--He{\ss} (DKH2) ground
  state energy at large nuclear charge. They raise a question about
  the full Hamiltonian: does its ground state energy become negative
  before it loses its lower bound? We answer this question for one
  electron of mass $m>0$ in the field of a Coulomb point nucleus,
  including the electron rest energy in the energy reference. The energy of every state is positive at $Z\alpha=1$; more
  precisely, the Hamiltonian is bounded below by $0.0016$ times the
  free relativistic energy. Positivity persists through $Z\alpha=1.0015$. An
  explicit trial state has negative energy at $Z\alpha=1.006077$, below the
  known stability threshold $(Z\alpha)_*=1.00607734204458\ldots$. At that
  threshold the ground state energy is less than $-0.00111\,mc^2$. There is
  a unique zero of the ground state energy, and its coupling satisfies the
  rigorous bounds $1.0015<(Z\alpha)_{\mathrm z}<1.00607643590$. Thus the full
  DKH2 Hamiltonian can have negative total energy while remaining
  bounded from below.  The results clarify the interpretation of
  strong-coupling numerical calculations and provide reference bounds
  for the point-nucleus model.
\end{abstract}
\maketitle
\noindent\textbf{Keywords:} Douglas--Kroll--He{\ss} Hamiltonian;
Jansen--He{\ss} operator; relativistic quantum chemistry;
Coulomb point nucleus; energy bounds.

\section{Introduction}
\label{sec:intro}

The Douglas--Kroll--He{\ss} transformation separates the electronic and
positronic components of the Dirac Hamiltonian. Keeping terms through
second order in the external potential gives the DKH2 Hamiltonian,
also known as the Jansen--He{\ss} operator
\cite{Hess86,JH89,RW04}. Here we consider one electron in the field of
an infinitely heavy point nucleus. This simple system allows a precise
comparison between numerical electronic-structure calculations and
properties of the full Hamiltonian.

For the point nucleus the Dirac ground state energy, including the
rest energy, is
\begin{equation}\label{eq:dirac}
 E_{1s}^{\rm Dirac}=mc^2\sqrt{1-(Z\alpha)^2},\qquad 0\le Z\alpha\le1.
\end{equation}
At the endpoint we take the limit from below. How closely does DKH2
follow this curve as the Dirac energy approaches zero? We prove that
at $Z\alpha=1$ the DKH2 ground state energy is still at least
$0.0016\,mc^2$, about $30$ Hartree for an electron. It passes through
zero at a larger charge, before the DKH2 Hamiltonian loses its lower bound.

The energy reference matters in such a comparison. Chemical energy
tables usually subtract the electron rest energy. A negative value in
that convention describes ordinary binding. In this paper the rest
energy is included: a negative \emph{total} energy lies below a
different reference. We ask whether such an energy can occur while the
Hamiltonian still has a finite lower bound. A finite lower bound rules
out states with arbitrarily negative energy; it does not require the
energy of every state to be positive.

\subsection{What van W\"ullen's calculations show}

Van W\"ullen's study of Douglas--Kroll eigenfunctions \cite{vW09}
provides a direct numerical reason to examine this question. He considers
hydrogen-like ions with the point-nucleus potential $-Z/r$. His calculations
address the $1s$ state; the spherical-wave construction uses the
$s_{1/2}$ channel ($\kappa=-1$) explicitly
\cite[pp.~200--201]{vW09}.

Figure~1 of that work shows the scaled $1s$ orbital energy from
calculations with 200 Gaussian basis functions. The horizontal axis
extends to $Z=140$. The DKH2 and Dirac curves remain close and fall
steeply near $Z=137$, which the accompanying text describes as
\emph{divergence-like} behaviour \cite[p.~202]{vW09}.
This graph reaches substantially larger charges than the detailed
tabulated convergence studies.

Van W\"ullen subtracts the rest energy before defining the DKH1 and DKH2
Hamiltonians \cite[p.~200, Eqs.~(5)--(6)]{vW09}. In Hartree units, with
the electron mass set to one, his plotted ordinate
$y=E_{1s}/Z^2$ therefore corresponds to
\begin{equation}\label{eq:vw-energy-reference}
 \frac{E_{\mathrm{total}}}{c^2}=1+(Z\alpha)^2y,
 \qquad Z\alpha=\frac Zc.
\end{equation}
Zero total energy is represented by $y=-(Z\alpha)^{-2}$; the horizontal level
$y=-1$ has this meaning only at $Z\alpha=1$.
On this scale our bound at unit coupling reads
\begin{equation}
 y_{\rm DKH2}\geq-0.9984,\qquad y_{\rm Dirac}=-1
 \qquad (Z\alpha=1).
\end{equation}
The bound concerns the exact DKH2 ground state energy.
In the rightmost part of the figure, the DKH2 curve extends below
$y=-1$ at $Z>c$. Those finite-matrix values are therefore negative even
after restoring the rest energy. The figure does not determine whether
they occur before the full Hamiltonian loses its lower bound. It also
does not give a separate numerical value or an error bound at the exact
coupling $Z\alpha=1$.

The convergence studies explain why this distinction deserves attention.
Tables~1--3 of Ref.~\cite{vW09} concern $Z=80$, $120$ and $130$.
At $Z=130$, the DKH2 energy without rest energy is
$-12528.012426$ Hartree with 64,000 spherical waves, compared with
$-12577.837687$ Hartree with 200 Gaussians
\cite[Table~3, p.~203]{vW09}. Their difference, about $49.83$ Hartree,
is a difference between two approximations, not a proved error bound.
The paper distinguishes errors due to the finite orbital expansion,
the approximate resolution of the identity in operator products,
and the representation of momentum-dependent operators. The Gaussian
result is used provisionally as the reference when fitting convergence
rates \cite[pp.~201--203]{vW09}.

\subsection{The question addressed here}

Van W\"ullen's principal concern is the behaviour of eigenfunctions
near the nucleus and the convergence of their basis expansions. His
results motivate a further question, which we formulate as follows:
\begin{quote}
Does the full point-Coulomb DKH2 Hamiltonian acquire a negative total
energy before it ceases to be bounded from below, while remaining
strictly positive at $Z\alpha=1$?
\end{quote}
We answer both parts affirmatively. The point is the location of the
negative energy \emph{inside} the range where the Hamiltonian remains
bounded from below. Negative eigenvalues of finite matrices at still
larger couplings do not settle that question.

The mathematical literature had suggested a different answer.
Brummelhuis, Siedentop and Stockmeyer determined the stability threshold
and conjectured positivity at every smaller coupling
\cite[p.~170]{BSS}. Iantchenko and Jakuba\ss a-Amundsen established
positivity on smaller intervals, including a numerically supported
bound for $Z\alpha<0.8368\ldots$, and repeated the conjecture of positivity
throughout the subcritical range \cite[Proposition~2 and p.~1097]{IJ}.
Our negative trial state at a strictly subcritical coupling disproves
that conjecture.

\section{Hamiltonian and energy convention}\label{sec:physical-model}

We use Hartree units, so $\alpha=1/c$ and the physical electron has
mass one. We retain $m>0$ to exhibit the mass dependence.
For physical momentum $\mathbf P$ the free energy is the multiplier
\begin{equation}
 E_{\mathbf P}=\sqrt{c^2|\mathbf P|^2+m^2c^4}.
\end{equation}
We write $\hat H^{\rm DKH2}(Z\alpha)$ for the electronic Hamiltonian
through second order in the external potential \cite{JH89,RW04}.
Its ground state energy includes the rest energy,
\begin{equation}
 E_0(Z\alpha)=\inf\sigma\bigl(\hat H^{\rm DKH2}(Z\alpha)\bigr).
\end{equation}
We measure momentum in units of $mc$ and energy in units of $mc^2$.
With $\mathbf p=\mathbf P/(mc)$, $p=|\mathbf p|$, we have
$E_{\mathbf P}=mc^2\epsilon_p$. We denote multiplication by
$\epsilon_p$ by $\epsilon$. The corresponding unitary dilation gives
\begin{equation}\label{eq:operator}
 \hat H^{\rm DKH2}(Z\alpha)\cong mc^2 H_{Z\alpha},\qquad
 H_{Z\alpha}=\epsilon-Z\alpha\,\mathcal E_1+(Z\alpha)^2\mathcal E_2,
 \qquad \epsilon_p=\sqrt{1+p^2}.
\end{equation}
Here $\cong$ denotes unitary equivalence. To relate this convention
to the usual free-particle transformation, let
$K_p=(\epsilon_p+1)^{-1}$, $A_p=[(\epsilon_p+1)/(2\epsilon_p)]^{1/2}$
and $X_{\mathbf p}=K_p\boldsymbol\sigma\cdot\mathbf p$, with the Pauli matrices
$\boldsymbol\sigma$. Let $U$ act by multiplication by $U_{\mathbf p}$. The positive and negative free spinors are the
columns of the block matrix
\begin{equation}
 U_{\mathbf p}=A_p\begin{pmatrix}1&-X_{\mathbf p}\\ X_{\mathbf p}&1\end{pmatrix}.
\end{equation}
For the positive Coulomb factor $C=1/|\mathbf x|$ in the scaled
coordinates, set $C_{ab}=(U^*CU)_{ab}$, $a,b\in\{+,-\}$. With $q=|\mathbf q|$ we obtain
\begin{equation}
 \mathcal E_1=C_{++},\qquad
 \mathcal E_2=\tfrac12(C_{+-}Y^*+YC_{-+}),\qquad
 Y(\mathbf p,\mathbf q)=
 \frac{C_{+-}(\mathbf p,\mathbf q)}{\epsilon_p+\epsilon_q}.
\end{equation}
Indeed the first-order rotation removes the off-diagonal potential
by solving $\epsilon Y+Y\epsilon=C_{+-}$. The electronic block of the resulting second-order
commutator gives the symmetrized product above. Thus $\mathcal E_1\ge0$.
We need no assumption on the sign of $\mathcal E_2$.
Appendix~\ref{sec:model} gives the radial formulae and their form domain
in the convention of Refs.~\cite{BSS,IJ}.

For this model the stability threshold is known exactly
\cite{BSS}. It is the smaller positive root of
\begin{equation}\label{eq:critical}
 \begin{gathered}
 \Phi_{Z\alpha}(0):=1-\frac{Z\alpha}{2}\left(\frac\pi2+\frac2\pi\right)
       +\frac{(Z\alpha)^2}{8}\left(\frac\pi2-\frac2\pi\right)^2=0,\\
 (Z\alpha)_*=1.00607734204458\ldots.
 \end{gathered}
\end{equation}
For $0\leq Z\alpha\leq (Z\alpha)_*$ the energy is bounded from below.
For $Z\alpha>(Z\alpha)_*$ it can decrease without bound.
We use \emph{stability threshold} only in this precise, one-electron
sense. The threshold at which the ground state energy passes through zero
is a different quantity; we denote it by $(Z\alpha)_{\mathrm z}$.

\section{Energy bounds and the zero crossing}\label{sec:results}

Our lower bound applies to every admissible state, irrespective of its
angular momentum. An inequality such as $\hat H^{\rm DKH2}(1)\geq0.0016E_{\mathbf P}$ means
that
\begin{equation}
 \langle\psi,\hat H^{\rm DKH2}(1)\psi\rangle
 \geq0.0016\,\langle\psi,E_{\mathbf P}\psi\rangle
\end{equation}
for every state for which the energy is defined. The brackets are
understood as energy forms when an operator expectation is not
defined separately.

\begin{theorem}[Positive and negative total energies]\label{thm:main}
For every $m>0$ the following assertions hold.
\begin{enumerate}
\item At unit coupling,
\begin{equation}\label{eq:unit-main}
 \hat H^{\rm DKH2}(1)\geq0.0016\,E_{\mathbf P},
 \qquad E_0(1)\geq0.0016\,mc^2.
\end{equation}
Moreover, $E_0(Z\alpha)>0$ for $0\leq Z\alpha\leq1.0015$.
\item Let $(Z\alpha)_0=1.006077$ and $\nu=1/1250$. In the dimensionless
radial momentum convention of Appendix~\ref{sec:model}, the $\kappa=-1$
amplitude
\begin{equation}\label{eq:regular-main}
 f_\nu(p)=\frac{p^{1-\nu}}{\epsilon_p(\epsilon_p+1)},
\end{equation}
has finite kinetic energy and a strictly negative DKH2 quadratic form value for every
$Z\alpha\in[(Z\alpha)_0,(Z\alpha)_*]$. At the critical coupling,
\begin{equation}\label{eq:critical-main}
 E_0((Z\alpha)_*)<-0.00111\,mc^2.
\end{equation}
\item There is a unique $(Z\alpha)_{\mathrm z}\in(0,(Z\alpha)_*)$ such that
$E_0((Z\alpha)_{\mathrm z})=0$. It is independent of $m$, and
\begin{equation}\label{eq:zero-main}
 1.0015<(Z\alpha)_{\mathrm z}<1.00607643590.
\end{equation}
At this coupling, zero is an eigenvalue of finite multiplicity.
\end{enumerate}
\end{theorem}

The inequalities express three distinct conclusions. First, at $Z\alpha=1$
the energy of every normalized state is separated from zero by at
least $0.0016\,mc^2$. Second, an explicitly known state has negative
energy before $(Z\alpha)_*$ is reached. Third, the change of sign of the
ground state energy occurs only once.

The strict relation $(Z\alpha)_0<(Z\alpha)_*$ is essential to the second conclusion
and to the contradiction of the published positivity conjecture.
The stronger bound at the endpoint in \eqref{eq:critical-main}
comes from a separate limiting trial calculation in which a
high-momentum cutoff is removed under explicit control
(Appendix~\ref{neg:section}).

The value $Z\alpha=1$ corresponds to $Z=c\simeq137.036$; it is not exactly
the integer charge $Z=137$. The point-nucleus model is used here
with continuously variable coupling. These large charges test the
strong-coupling behaviour of the approximation.

The angular momentum reduction gives some further information.
Every channel with total angular momentum $j\geq3/2$ remains
positive throughout $0\leq Z\alpha\leq (Z\alpha)_*$, by
Lemma~\ref{lem:quadratic}. Only the channels $\kappa=\pm1$
can therefore produce the first zero. Our negative trials lie in
$\kappa=-1$. The theorem does not determine which of the two channels
reaches zero first.

\section{How the bounds are established}\label{sec:method-overview}

\subsection{Why positive and negative energies require different tests}

Even if a finite matrix is an exact Rayleigh--Ritz restriction of the
Hamiltonian to a trial space $\mathcal V_n$, its lowest eigenvalue is
an upper bound:
\begin{equation}
 E_0(Z\alpha)\leq
 \inf_{\substack{\psi\in\mathcal V_n\\\|\psi\|=1}}
 \langle\psi,\hat H^{\rm DKH2}(Z\alpha)\psi\rangle.
\end{equation}
A positive result leaves open the possibility of a lower-energy state
outside that space. In an implemented DKH calculation, the evaluation
of the matrix elements can introduce additional approximations, as
van W\"ullen discusses \cite{vW09}.

A single admissible trial state with a rigorously negative expectation
value proves that the ground state energy is negative. Positivity requires
an estimate valid for all states. We therefore use different methods
for the two signs.

\subsection{A lower bound valid for all states}

Spherical symmetry separates the Hamiltonian into angular momentum
channels. An analytic estimate controls the second-order correction
uniformly and proves positivity for $j\geq3/2$
(Appendix~\ref{sec:model}). The two $j=1/2$ channels require a
more accurate treatment.

For these channels we divide the energy form by the free relativistic
energy. This gives the bounded operator
$\mathcal A_{Z\alpha}=\epsilon^{-1/2}H_{Z\alpha}\epsilon^{-1/2}$ and turns the desired bound into
$\mathcal A_1\geq0.0016I$. Its radial integral kernel can be tested with a
suitable positive weight. A bound on the weighted integral of each
kernel row then gives a bound for every radial state; this is the
weighted Schur test used in Appendix~\ref{sec:positive}.
The calculation retains the cancellation between the attraction
and the second-order contribution. Replacing both contributions by
separate absolute bounds would lose that information.

We evaluate the weighted integrals by floating-point arithmetic
with an a priori analysis of rounding errors. Interval arithmetic
encloses the quadrature weights and the elementary functions used
as inputs. Analytic estimates control the logarithmic singularity,
interpolation between grid points and both tails. Together these
estimates give a bound for every momentum. A coupling comparison extends it through $Z\alpha=1.0015$.

\subsection{Negative trial energies and their error bounds}

Near $(Z\alpha)_*$ the important cancellation occurs at high momentum.
The trial in \eqref{eq:regular-main} decays slowly enough to retain
this contribution, but fast enough to have finite kinetic energy.
For $(Z\alpha)_0=1.006077$ its energy is strictly negative after all errors
have been included (Appendix~\ref{neg:section}).

The critical-point estimate uses a limiting trial whose separate
kinetic and potential integrals are divergent. We first introduce
smooth finite cutoffs, combine the energy terms, and prove that
their sum converges as the cutoff is removed. The variational
principle is applied to these admissible cutoff states. Thus the
negative energy does not rely on subtracting divergent numerical
integrals.

A more flexible trial state gives the upper bound
$(Z\alpha)_{\mathrm z}<1.00607643590$
(Appendix~\ref{zero:section}). In both calculations the slowly
decaying leading term at high momentum is integrated analytically;
only the remaining part is evaluated numerically. A \emph{certified
interval} here means an interval proved to contain the exact answer
after including quadrature, truncation and rounding errors.
The resulting interval for the trial energy lies strictly below zero.

\subsection{Why there is only one zero}

The Hamiltonian depends quadratically on $Z\alpha$, so monotonic decrease
of its energy should not be assumed without proof. Instead,
Kato's Coulomb bound implies that $(Z\alpha)^{-2}\mathcal A_{Z\alpha}$ decreases strictly
throughout the interval of interest; the comparison is given in
\eqref{eq:scaled-monotonicity}. Its lowest value can therefore cross
zero at most once. The positive lower bound and the negative trial
show that a crossing does occur. Appendix~\ref{sec:unique-zero}
then verifies that this is also the unique zero of the physical
ground state energy $E_0(Z\alpha)$ and that it is an isolated bound-state
eigenvalue.

The appendices give the proofs and the numerical error estimates. The accompanying README gives instructions for running the six
Python programs embedded in the source.

\section{Numerical estimate of the coupling at zero energy}\label{zero:numerics}

The theorem gives a rigorous interval for $(Z\alpha)_{\mathrm z}$. To estimate
its location more closely, we also performed variational calculations
in successively larger $\kappa=-1$ trial spaces. These calculations give
\begin{equation}\label{eq:zero-numerical}
 \widehat{(Z\alpha)}_{\mathrm z}\simeq1.00607643586.
\end{equation}
The hat marks a numerical estimate. Only the upper bound
\eqref{eq:zero-main} has been proved at this precision; we do not
claim a matching lower bound for the full Hamiltonian.

\subsection{Trial functions and numerical convergence}

The high-momentum part of a near-zero state is important in this
calculation. We use logarithmic momentum $t=\log p$ and a trial
profile with a slow exponential decrease in $t$, corresponding to
a slow power-law decrease in $p$. The exponent is chosen near the small positive root of $\Phi_{Z\alpha}(i\nu)=0$, with $\Phi_{Z\alpha}(i\nu)$ defined in
\eqref{eq:mellin}. In the high-momentum limit the energy density of $e^{-\nu t}$
is $\Phi_{Z\alpha}(i\nu)e^{-2\nu t}$. Setting the coefficient to zero
therefore cancels the leading term. The
rigorous upper bound does not assume that an actual eigenfunction
has this asymptotic form.

More precisely, let $\epsilon(t)=\epsilon_{e^t}$, $z=p/(1+p)$ and
$w_b=e^{-\nu t}(1-\epsilon(t)^{-1})$, with $\nu=0.00136815$ fixed in all the trial spaces of this section.
The $n+1$ trial functions are $w_b$ and
$w_b(1-z)T_k(2z-1)$, $0\leq k<n$, where $T_k$ are Chebyshev
polynomials. The radial amplitude represented by a profile $w$
is $f(p)=w(\log p)/p$ (Appendix~\ref{sec:model}).

We integrate over $-32\leq t\leq48$ in unit panels with
14 Gauss--Legendre points per panel. In the inner integration,
successive halving of the panels resolves the logarithmic
singularity of the radial Coulomb kernel $q_0$
(Appendix~\ref{sec:model}). The shifts satisfy $2^{-49}\leq |x|\leq46$.
For $t>48$ we integrate the leading exponential term analytically. The bilinear version of
\eqref{eq:local} gives the kinetic, Coulomb and second-order
matrices. We eliminate the polynomial coefficients and solve
the remaining scalar equation for the zero; this elimination is
the Schur complement of the polynomial block. The eliminated block was checked
numerically to be strictly positive at each computed zero.

\begin{table}[htbp]
\centering
\caption{Zeros of the lowest Ritz energy in the $\kappa=-1$ channel.
The zero of the exact Ritz minimum in each space is an upper bound on
$(Z\alpha)_{\mathrm z}$, since the unrestricted infimum is no larger
than the Ritz energy. The entries approximate these zeros.
Neither quadrature nor rounding errors have been bounded here.}
\label{tab:ritz-zero}
\begin{tabular}{rc}
\toprule
Dimension of trial space & Coupling at zero energy\\
\midrule
17 & 1.00607643594445\\
25 & 1.00607643588389\\
33 & 1.00607643586896\\
41 & 1.00607643586369\\
53 & 1.00607643586074\\
\bottomrule
\end{tabular}
\end{table}

At $Z\alpha=1.00607643586074$ (dimension 53), solving $\Phi_{Z\alpha}(i\nu)=0$ gives
$\nu\simeq0.0013681494$. Changing the 25-dimensional calculation to
10 Gauss points and the range $[-26,40]$ preserves the displayed
digits of that trial-space zero. A second basis, using a different
compactification of momentum and Jacobi polynomials, gave the
same estimate \eqref{eq:zero-numerical} at the quoted precision.
These comparisons support the estimate, but do not replace a
lower bound on states outside the trial spaces.

At the estimated crossing, a generalized Ritz calculation in
$\kappa=+1$ gives $0.7093868$, $0.7093212$ and $0.7093203$
for dimensions 6, 9 and 13, respectively, in units of $mc^2$.
These positive values are numerical approximations to variational
upper bounds for that channel's ground state energy. They suggest a
$\kappa=-1$ crossing, but do not
prove that the $\kappa=+1$ channel cannot reach zero earlier.

\subsection{Comparison with the scale of the published graph}

Theorem~\ref{thm:main} gives a lower bound on the separation of the
two thresholds. For comparison, the last entry of Table~\ref{tab:ritz-zero}
gives a numerical estimate. In the same units these are
\begin{equation}
 \begin{aligned}
 (Z\alpha)_*-(Z\alpha)_{\mathrm z}&>9.0614\cdot10^{-7},\\
 (Z\alpha)_*-\widehat{(Z\alpha)}_{\mathrm z}&\simeq9.0618\cdot10^{-7}.
 \end{aligned}
\end{equation}
Indeed, at $Z\alpha=1.00607734204$ the polynomial in \eqref{eq:critical}
is greater than $4\cdot10^{-12}$ by substitution of
$3.14159265358979<\pi<3.14159265358980$. It is decreasing up to this
point, so its first root is larger. Subtracting the upper bound in
\eqref{eq:zero-main} proves the first line. The second line provides
no upper bound on the separation. With $c\simeq137.036$, the estimate corresponds
to a difference in nuclear charge of about
$1.24\cdot10^{-4}$, near the estimated zero
$\widehat Z_{\mathrm z}=c\widehat{(Z\alpha)}_{\mathrm z}\simeq137.8687$.
Such a difference cannot be resolved in van W\"ullen's
Fig.~1, whose horizontal scale covers $0\leq Z\leq140$
\cite{vW09}.

\begin{figure}[htbp]
\centering\small
\setlength{\unitlength}{1pt}
\begin{picture}(390,143)
\put(4,132){\textbf{Coupling $Z\alpha$}}
\put(20,110){\line(1,0){350}}
\put(20,106){\line(0,1){8}}\put(20,99){\makebox(0,0){$1$}}
\put(106.39,106){\line(0,1){8}}\put(106.39,99){\makebox(0,0){$1.0015$}}
\put(370,106){\line(0,1){8}}\put(370,99){\makebox(0,0)[r]{$(Z\alpha)_*$}}
\put(4,78){\textbf{Last millionth of the stability interval}}
\put(20,62){\line(1,0){350}}
\put(52.84,58){\line(0,1){8}}\put(52.84,50){\makebox(0,0){$\widehat{(Z\alpha)}_{\rm z}$}}
\put(250.28,58){\line(0,1){8}}\put(250.28,50){\makebox(0,0){$1.006077$}}
\put(370,58){\line(0,1){8}}\put(370,50){\makebox(0,0)[r]{$1.00607734204458\ldots$}}
\put(4,30){\textbf{Ritz estimate and rigorous upper bound}}
\put(20,17){\line(1,0){350}}
\put(78.333,13){\line(0,1){8}}\put(78.333,5){\makebox(0,0){$1.00607643586$}}
\put(311.667,13){\line(0,1){8}}\put(311.667,5){\makebox(0,0){$1.00607643590$}}
\end{picture}
\caption{Each axis is linear. Positivity holds through $1.0015$.
The middle axis shows the final $10^{-6}$ below the stability threshold.
On the bottom axis the left mark is numerical and the right mark
is proved. Whether the exact zero lies between them remains open.}
\label{fig:couplings}
\end{figure}
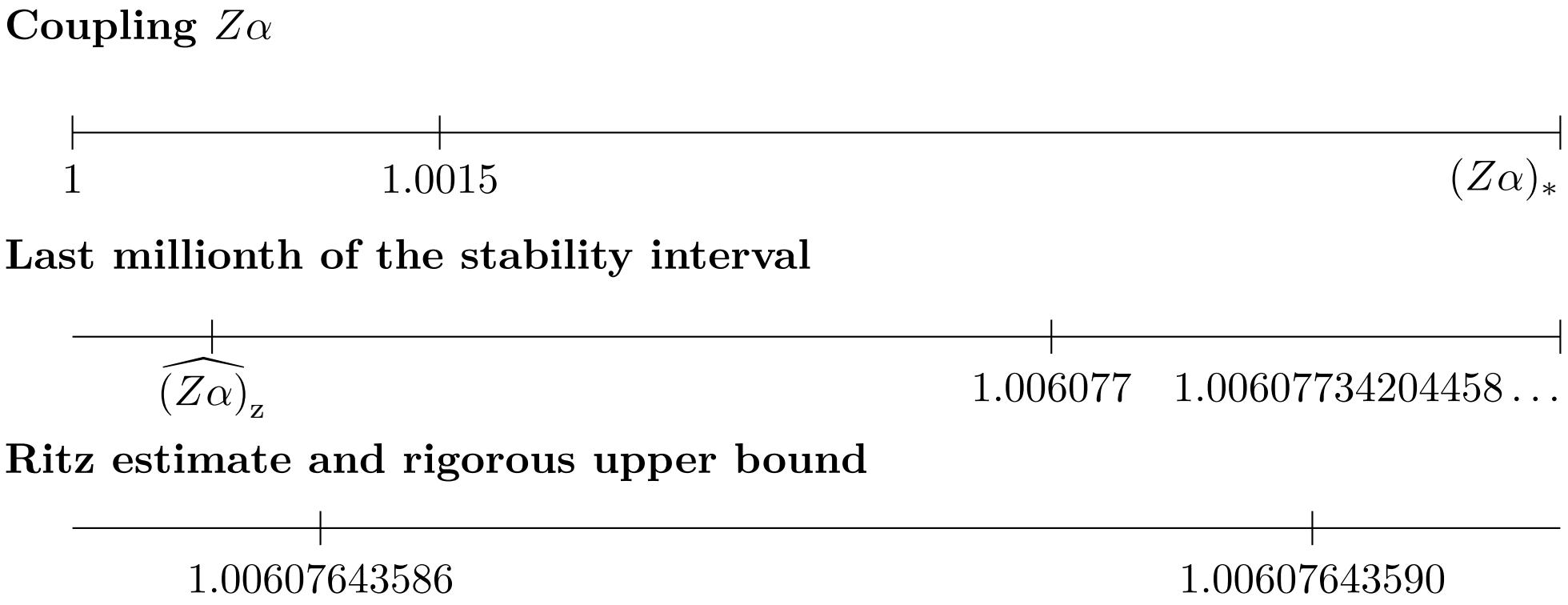

Figure~\ref{fig:couplings} separates the three scales involved.

An integer-charge survey would also miss the interval between the two thresholds. $Z=137$
corresponds to $Z\alpha\simeq0.999737$, whereas $Z=138$ already gives
$Z\alpha\simeq1.007035>(Z\alpha)_*$. The sign question therefore requires
varying $Z\alpha$ continuously and controlling the limiting operator
near its threshold. The original plot motivates this investigation;
its apparent steep descent does not determine the ordering of
the two thresholds.

\section{Discussion}\label{sec:discussion}

For a point nucleus the DKH2 ground state energy passes through zero
while the Hamiltonian is still bounded from below.
The operator is strictly positive at $Z\alpha=1$ and remains so on a
slightly larger interval. At a strictly subcritical coupling,
an admissible state already has negative total energy.
The two properties are therefore distinct even for the
one-electron model.

This result gives a precise interpretation of the question
suggested by van W\"ullen's strong-coupling curves. His
finite-matrix calculations already display negative total
energies at large $Z$. Our contribution is a controlled negative
energy in the range where the full Hamiltonian is still bounded
from below, together with a lower bound for all states at $Z\alpha=1$.
The negative trial energy disproves the subcritical positivity
conjecture of Refs.~\cite{BSS,IJ}.

For numerical electronic-structure methods, the lower bounds
and the explicit negative trials provide reference tests with
different purposes. A lower bound checks whether a numerical
approximation has introduced energies that are too low.
A trial with controlled negative energy checks whether a basis
can represent the states responsible for the change of sign.
The high-momentum contribution is essential in the latter test,
and the error estimates show how it can be treated without
replacing the infinite momentum range by an uncontrolled cutoff.

The direct scope is the full second-order, one-electron
Hamiltonian for a point nucleus. The conclusions concern its
strong-coupling behaviour; they provide neither molecular
energy error estimates nor a result for a finite nuclear
charge distribution. As van W\"ullen emphasizes, the
point-nucleus limit is nevertheless relevant to understanding
the dependence of relativistic calculations on the chosen
nuclear model \cite{vW09}.

Two quantitative questions remain. The long decimal estimate
for $(Z\alpha)_{\mathrm z}$ still lacks a comparably sharp rigorous
lower bound, and the available positive $\kappa=+1$ variational
values do not rigorously identify the first crossing as a
$\kappa=-1$ state. Neither limitation affects the proved separation
between positivity and boundedness from below.

\clearpage
\appendix

\section{Radial formulation and energy estimates}\label{sec:model}

\begin{table}[ht]
\centering\small
\caption{Notation for the physical and scaled problems.}\label{tab:notation}
\begin{tabular}{@{}lp{.61\linewidth}@{}}
\toprule
Symbol & Meaning\\\midrule
$\hat H^{\rm DKH2}, E_0,E_{\mathbf P}$ & Physical Hamiltonian, ground state energy and free energy, all including rest energy.\\
$\mathbf P,\mathbf p,p$ & Physical momentum, $\mathbf p=\mathbf P/(mc)$ and $p=|\mathbf p|$.\\
$H_{Z\alpha},\epsilon_p,\epsilon$ & Scaled Hamiltonian, free energy in units of $mc^2$ and multiplication by this energy.\\
$\mathcal E_1,\mathcal E_2$ & Coefficients of $-Z\alpha$ and $(Z\alpha)^2$ in \eqref{eq:operator}.\\
$(Z\alpha)_{\rm z},(Z\alpha)_*$ & Zero of $E_0$ and limit of stability. $\widehat{(Z\alpha)}_{\rm z}$ denotes the Ritz estimate.\\
$j,\ell,\kappa,\Omega$ & Total and orbital angular momenta, Dirac quantum number and spherical spinor.\\
$A_p,A_p K_p p$ & Magnitudes of the upper and lower free spinor coefficients.\\
$t,t',p_t,\epsilon(t)$ & Logarithmic momenta, $p_t=e^t$ and $\epsilon(t)=\epsilon_{p_t}$.\\
$f,w,u$ & Radial amplitude and the two functions in \eqref{eq:radial-variables}.\\
$L,W$ & First and second interactions after division on both sides by $\sqrt{\epsilon}$, see \eqref{eq:normalized-operator}.\\
$\nu,\Phi_{Z\alpha}(i\nu)$ & Decay exponent and coefficient of the exponential in the high-momentum limit, see \eqref{eq:mellin}.\\
\bottomrule
\end{tabular}
\end{table}
\subsection{Scaling and angular-momentum channels}
The Coulomb potential is spherically symmetric, so the angular dependence
can be separated from the radial momentum dependence. We use the scaled Hamiltonian in \eqref{eq:operator}.
For $Z\alpha<(Z\alpha)_*$ the
admissible states for the energy form are those with finite free kinetic
energy, namely the form domain $H^{1/2}(\R^3;\mathbb C^2)$
\cite{BSS}. At $Z\alpha=(Z\alpha)_*$ we use the Friedrichs form closure: the
energy form bounded from below is extended by closure from the initial smooth
trial functions.

Each partial wave is a channel of fixed total angular momentum.
In such a channel let $j\in\{1/2,3/2,\ldots\}$,
$\ell=j\pm1/2$, and $\ell'=2j-\ell$. A spherical spinor carries the
angular dependence and has unit angular norm. We write $\Omega$ for this spinor, suppressing its angular
indices, and $\widehat{\mathbf p}=\mathbf p/p$ for the unit direction.
The hat on $\psi$ denotes the unitary Fourier transform. The radial amplitude
$f$ is determined by
\begin{equation}
 \widehat\psi(\mathbf p)=p^{-1}f(p)\Omega(\widehat{\mathbf p}),
 \qquad \|\psi\|^2=\int_0^\infty |f(p)|^2\dd p.
\end{equation}
We use Dirac's angular quantum number
$\kappa=(\ell-j)(2j+1)$. Thus $\kappa=-1$ denotes the $s_{1/2}$
channel and $\kappa=+1$ the $p_{1/2}$ channel. For $t=\log p$, $t'=\log p'$, the argument of the Legendre function in the radial Coulomb kernel is $(p^2+p'^2)/(2pp')=\cosh(t-t')$. Logarithmic momentum
therefore turns its angular factors into convolution kernels.
We use $p_t=e^t$ and $p_{t'}=e^{t'}$ and set
\begin{gather}
 \epsilon(t):=\epsilon_{p_t},\qquad
 A_{p_t}K_{p_t}p_t=\sqrt{(1-1/\epsilon(t))/2},
 \label{eq:coefficients}\\
\xi_t=\sqrt{p_t/\epsilon(t)},\qquad
 \widetilde A_t=\xi_t A_{p_t},\quad\widetilde B_t=\xi_t A_{p_t}K_{p_t}p_t,
 \qquad q_\ell(x)=Q_\ell(\cosh x).\label{eq:normalized-coefficients}
\end{gather}
Here $Q_\ell$ is the Legendre function of the second kind; these
functions arise from the angular integration of the Coulomb kernel.
For example $q_0(x)=\log\coth(|x|/2)$ behaves like $\log(2/|x|)$
near zero and like $2e^{-|x|}$ at infinity. Thus its singularity
is integrable, but direct evaluation at the diagonal is impossible.
We use two radial amplitudes for different purposes:
\begin{equation}\label{eq:radial-variables}
 w(t)=p_tf(p_t),\qquad
 u(t)=\sqrt{p_t \epsilon(t)}\,f(p_t)=w(t)/\xi_t.
\end{equation}
The first amplitude is convenient for evaluating trial energies. The
second absorbs the free kinetic-energy factor into its norm. Indeed,
\begin{equation}
 \|\psi\|^2=\int_\R |w(t)|^2e^{-t}\dd t,
 \qquad \langle\psi,\epsilon\psi\rangle
 =\int_\R\frac{\epsilon(t)}{p_t}|w(t)|^2\dd t=\|u\|_2^2.
\end{equation}

\subsection{Measuring the interaction relative to the free energy}
To prove positivity, it is useful to measure each interaction term
relative to the free kinetic energy. This is done by placing the inverse
square root of the free energy on both sides of the operator. The
resulting kinetic normalization $\mathcal A_{Z\alpha}=\epsilon^{-1/2}H_{Z\alpha}\epsilon^{-1/2}$ is a bounded
self-adjoint operator. A positive lower bound for this operator gives a
lower bound for the original energy proportional to the free kinetic
energy. Such an estimate is also called a coercive bound. In the $u$
representation the normalized operator is
\begin{equation}\label{eq:normalized-operator}
 \mathcal A_{Z\alpha}=I-Z\alpha L+(Z\alpha)^2W,
\end{equation}
where the free term is the identity and the interactions are represented
by the following integral kernels:
\begin{align}
 L(t,t')&=\frac{\widetilde A_t\widetilde A_{t'} q_\ell(t-t')
                  +\widetilde B_t\widetilde B_{t'} q_{\ell'}(t-t')}\pi,
 \label{eq:kernel-L}\\
 P(t,t')&=\frac{\widetilde A_t\widetilde B_{t'} q_\ell(t-t')
                  -\widetilde B_t\widetilde A_{t'} q_{\ell'}(t-t')}\pi,
 \qquad G(t,t')=P(t,t')\frac{\epsilon(t')}{\epsilon(t)+\epsilon(t')},\label{eq:kernel-PG}\\
 W&=\tfrac12(PG^*+GP^*).\label{eq:kernel-W}
\end{align}
These are the partial-wave formulae of \cite[eqs.~(18), (21)--(23)]{BSS}.
In particular, $W$ represents the physical quadratic term $\mathcal E_2$ after
this normalization. A uniform bound on the linear attraction is supplied
by Kato's inequality, applied to the four-component spinor in the
positive spectral subspace of the free Dirac operator.
\begin{equation}\label{eq:kato}
 0\leq L\leq\frac\pi2 I.
\end{equation}

\subsection{A one-dimensional expression for the trial energy}
For the negative-energy trials it is useful to combine the kinetic,
linear and quadratic terms before integrating over the outer momentum
variable. This exposes the cancellation at high momentum. For a real
trial in the channel $\kappa=-1$ put $\lambda=Z\alpha/\pi$ and
\begin{equation}
 k=q_0+q_1,\qquad d=q_0-q_1,\qquad
 h(x)=\frac1{1+e^x}-\frac12.
\end{equation}
The inner integrations can be collected into five functions. With
$t'=t+x$, $p=e^t$ and $p'=e^{t'}$, define
\begin{align}
 C_w(t)&=\int_\R[A_p A_{p'} q_0(x)+A_pK_pp A_{p'}K_{p'}p' q_1(x)]w(t')\dd x,\\
 M_w(t)&=\int_\R[A_pK_pp A_{p'} q_0(x)-A_p A_{p'}K_{p'}p' q_1(x)]w(t')\dd x,\\
 F_w(t)&=\int_\R\frac{p}{\epsilon(t)+\epsilon(t')}
                  [A_pK_pp A_{p'} q_0(x)-A_p A_{p'}K_{p'}p' q_1(x)]w(t')\dd x,\\
 D_w(t)&=\int_\R d(x)w(t')\dd x,
 \qquad H_w(t)=\int_\R d(x)h(x)w(t')\dd x.
\end{align}
The combined energy integrand is then
\begin{equation}\label{eq:local}
 \Lloc_1[w](t)=\frac{\epsilon(t)}{p_t}w(t)^2-\lambda w(t)C_w(t)
 +\lambda^2\left(M_w(t)F_w(t)-\frac14D_w(t)H_w(t)\right).
\end{equation}
The subscript $1$ indicates unit mass in the scaled variables.
We suppress the dependence on $Z\alpha$ in both densities.
In \eqref{eq:homogeneous},
the subscript $0$ below denotes its homogeneous, massless counterpart.
Here ``local density'' means an integrand in the outer logarithmic
momentum variable. The five inner integrals still depend on the full
trial function, so the nonlocal interaction has been retained. For
admissible real trials,
\begin{equation}\label{eq:local-form}
 \J_{Z\alpha}[f]:=\langle f,H_{Z\alpha} f\rangle
       =\int_\R\Lloc_1[w](t)\dd t.
\end{equation}
The bracket in \eqref{eq:local-form} denotes the energy quadratic form.
Finite kinetic energy is sufficient for these trials; membership in the
more restrictive operator domain of $H_{Z\alpha}$ is not required. The
quadratic contribution can be checked directly against the normalized
kernels. Equations~\eqref{eq:radial-variables} and
\eqref{eq:kernel-PG} give
\begin{equation}
 (P^*u)(t)=\frac{\xi_t}{\pi}M_w(t),\qquad
 (G^*u)(t)=\frac{F_w(t)}{\pi\xi_t},
 \quad\langle u,Wu\rangle=\frac1{\pi^2}\int_\R M_wF_w\dd t.
\end{equation}
The subtraction involving $D_wH_w$ does not change the total energy.
For real $w\in L^2(\R)$ its integral vanishes: convolution with the
even real kernel $d$ is self-adjoint, commutes with convolution with
the odd real kernel $dh$, and the latter is skew-adjoint. These symmetry
properties force the corresponding real inner product to be zero.
This proves \eqref{eq:local-form} first for compactly supported trials.
Approximation in the energy norm then extends the identity to the
finite-energy trials used here. The purpose of the subtraction is to
make the high-momentum cancellation visible in the integrand itself.
For the limiting critical trial, \eqref{eq:local-form} is used only
through the cutoff argument in Appendix~\ref{neg:section}.

The massless expression supplies the reference integrand for the
high-momentum tail:
\begin{equation}\label{eq:homogeneous}
 \Lloc_0[w]=w^2-\frac\lambda2w(k*w)
                       +\frac{\lambda^2}{8}(d*w)^2.
\end{equation}
Exponential profiles are especially useful because convolution acts on
them by scalar multiplication. For the formal exponential
$w(t)=e^{-\nu t}$, $|\nu|<1$, the pointwise value is
$\Phi_{Z\alpha}(i\nu)e^{-2\nu t}$, where
\begin{equation}\label{eq:mellin}
 \begin{split}
 \mathfrak q_0(\nu)&=\frac{\tan(\pi\nu/2)}{\nu},\qquad
 \mathfrak q_1(\nu)=\frac{\nu}{(1-\nu^2)\tan(\pi\nu/2)},\\
 \Phi_{Z\alpha}(i\nu)&=1-\frac{Z\alpha}{2}(\mathfrak q_0(\nu)+\mathfrak q_1(\nu))
                      +\frac{(Z\alpha)^2}{8}(\mathfrak q_0(\nu)-\mathfrak q_1(\nu))^2.
 \end{split}
\end{equation}
The removable limits at zero are $\mathfrak q_0(0)=\pi/2$ and $\mathfrak q_1(0)=2/\pi$.
The scalar factors are obtained from the Mellin formulae
$\int q_0(x)e^{-\nu x}\dd x=\pi \mathfrak q_0(\nu)$ and
$\int q_1(x)e^{-\nu x}\dd x=\pi \mathfrak q_1(\nu)$. These follow by integrating
the positive exponential series of the kernels, or from \cite{BSS}.
The formal exponential is used to evaluate the high-momentum tail;
it need not itself be an admissible trial over the whole momentum range.

\subsection{Bounding the energy decrease from the quadratic term}
A uniform lower bound on the quadratic contribution has two uses. It
allows the positivity result at unit coupling to be continued to a
coupling interval, and it keeps all higher angular-momentum channels
strictly positive throughout the stability range.
\begin{lemma}\label{lem:quadratic}
In every angular channel,
\begin{equation}\label{eq:eta}
 W\geq-\eta I,\qquad \eta=\frac{\sqrt3\,\pi^2}{1536}.
\end{equation}
If $j\geq3/2$, then for $0\leq Z\alpha\leq (Z\alpha)_*$,
\begin{equation}\label{eq:higher-channels}
 \mathcal A_{Z\alpha}\geq\left(1-\frac{2Z\alpha}\pi-\eta (Z\alpha)^2\right)I>0.34 I.
\end{equation}
\end{lemma}
\begin{proof}
Put $\Delta=G-P/2$. Completing the square isolates the term that can lower
the energy:
\begin{equation}
 W=\tfrac12(P+\Delta)(P+\Delta)^*-\tfrac12\Delta\Delta^*.
\end{equation}
Since $\sup\widetilde A_t^2=3\sqrt3/8$ and
$\sup\widetilde B_t^2=1/2$, and the two terms in $P$ are nonnegative
before subtraction,
\begin{equation}
 |P(t,t')|\leq\sqrt{3\sqrt3/16}\,q_0(t-t')/\pi.
\end{equation}
The logarithm of the energy changes no faster than logarithmic
momentum: the map $t\mapsto\log \epsilon(t)$ is one-Lipschitz. It follows that
\begin{equation}
 |\Delta (t,t')|\leq\frac{\sqrt{3\sqrt3/16}}{2\pi}
 q_0(t-t')\tanh(|t-t'|/2).
\end{equation}
With $y=\tanh(|x|/2)$ and $q_0(x)=-\log y$,
\begin{equation}
 \frac1\pi\int_\R q_0(x)\tanh(|x|/2)\dd x
 =\frac4\pi\sum_{n\geq0}(2n+2)^{-2}=\frac\pi6.
\end{equation}
Young's convolution inequality bounds the operator norm by the
integral of the absolute kernel. Applied to the preceding estimate,
it proves \eqref{eq:eta}. For $j\geq3/2$ both angular indices are at
least one, and $0\leq q_\ell,q_{\ell'}\leq q_1$. Using
$\int q_1=2$ and
$\widetilde A_t^2+\widetilde B_t^2=p_t/\epsilon(t)\leq1$ bounds $\langle u,Lu\rangle$ by $(2/\pi)\|u\|_2^2$. Inserting this bound and \eqref{eq:eta} into
\eqref{eq:normalized-operator} gives the first inequality
in \eqref{eq:higher-channels}. Its coefficient decreases on the
specified interval and exceeds $0.3482$ at $(Z\alpha)_*$, which proves the
last inequality.
\end{proof}

\section{Proof of positivity at unit coupling}\label{sec:positive}
We treat both parities in the $j=1/2$ sector. The higher angular-momentum
channels are covered by Lemma~\ref{lem:quadratic}. The task here is to
bound the full integral operator from below, including momenta between
and beyond the numerical grid points. We use the kinetic normalization
$\mathcal A_{Z\alpha}$ of \eqref{eq:normalized-operator}, which makes the free-energy term the identity.

For a symmetric kernel we obtain a weighted row by integrating
against a positive function of the second argument. The Schur test bounds the operator norm by the supremum of
the weighted row of the absolute kernel divided by the weight.
Here $\omega$ need not belong to $L^2$. We interpret all kernel
expressions acting on $\omega$ by integration. We call a row \emph{signed} when the signs of
the interaction terms are retained before integration. This preserves
the cancellation needed for a useful positivity bound.

Write $S=L-W$. To prove the $j=1/2$ part of
Theorem~\ref{thm:main}, we choose a positive weight $\omega$ and
bound the part of the kernel that prevents a direct use of the signed
row by a nonnegative symmetric kernel $R$. The required inequalities are
\begin{equation}\label{pos:schur}
 |S(t,t')|\leq S(t,t')+2R(t,t'),\qquad (\mathcal A_1\omega)(t)-2(R\omega)(t)\geq0.0016 \omega(t).
\end{equation}
Indeed, symmetry and
$2|u(t)u(t')|\leq |u(t)|^2\omega(t')/\omega(t)
+|u(t')|^2\omega(t)/\omega(t')$ bound $|\langle u,Su\rangle|$ by $\int |u(t)|^2\omega(t)^{-1}\int |S(t,t')|\omega(t')\dd t'\dd t$.
The first inequality bounds the absolute kernel needed by the Schur
test. The second bounds its weighted integral, giving
$\|S\|\leq1-0.0016$. The contribution of $W$ is retained in the
signed row. A separate allowance is needed only where the kernel of $W$ exceeds
that of $L$. The proof below first constructs this allowance and then
bounds the resulting row over the whole momentum range.

\subsection{A pointwise bound for the Schur remainder}\label{pos:majorant-section}

We work with the radial variables of Appendix~\ref{sec:model}, in
which the kinetic form is the ordinary squared norm on
$L^2(\mathbb R,\mathrm dt)$. Using \eqref{eq:kernel-PG} and \eqref{eq:kernel-W} we obtain
\begin{align}
 W(t,t')&=\int P(t,r)P(t',r)
 \tfrac12\left[\frac{\epsilon(r)}{\epsilon(r)+\epsilon(t)}+\frac{\epsilon(r)}{\epsilon(r)+\epsilon(t')}\right]\,\mathrm dr.
\end{align}
The sign of the mixed kernel is fixed within each parity, which
simplifies the estimate of the intermediate-momentum integral. These
signs also follow from \cite[Lemma~1]{IJ}. To see them directly, put
$q=q_0$ and use $q_1(x)\le e^{-|x|}q(x)$. By
$q_1=\cosh(x)q-1$, this is equivalent to
$\sinh |x|\,q(x)\le1$ and follows from
$\operatorname{artanh} z\le z/(1-z^2)$, $z=e^{-|x|}$.
Since $\mathrm d\log(\widetilde B_t/\widetilde A_t)/\mathrm dt=1/\epsilon(t)$,
$P$ is nonnegative for $\kappa=-1$ and nonpositive for $\kappa=+1$.
Its absolute value is bounded by $\zeta_t\gamma_r q(t-r)/\pi$,
where $(\zeta,\gamma)=(\widetilde A,\widetilde B)$ for $\kappa=-1$ and $(\widetilde B,\widetilde A)$ for $\kappa=+1$.

The remaining convolution can be controlled using a reflection of the
intermediate logarithmic momentum. Put $\mathcal C=q*q$. For $r'=t+t'-r$,
the average
$\vartheta(r)=\tfrac12[p_r/(p_r+p_t)+p_r/(p_r+p_{t'})]$ satisfies
$\vartheta(r')=1-\vartheta(r)$. Since $q(t-r)q(t'-r)$ is invariant under this reflection, its integral against $\vartheta$ is $\mathcal C(t-t')/2$.
For $\kappa=-1$
\begin{equation}
 \widetilde B_r^2\frac{\epsilon(r)}{\epsilon(r)+\epsilon(t)}\le\tfrac12\frac{p_r}{p_r+p_t};
\end{equation}
for $\kappa=+1$
\begin{equation}
 \widetilde A_r^2\frac{\epsilon(r)}{\epsilon(r)+\epsilon(t)}\le\tfrac12(1+1/\epsilon(r))\frac{p_r}{p_r+p_t}.
\end{equation}
The additional factor for $\kappa=+1$ is bounded in two ways,
using $1/\epsilon(r)\le1$ and
$p_r/[\epsilon(r)(p_r+p_t)]\le 1/p_t$. Keeping the better of the resulting
bounds gives
\begin{equation}
 0\le W(t,t')\le\frac{\zeta_t \zeta_{t'}}{4\pi^2}\,I_\kappa(t,t')\mathcal C(t-t'),
\end{equation}
\begin{equation}
 I_{-1}(t,t')=1,\quad I_{+1}(t,t')=1+\min(1,e^{-t}+e^{-t'}),
\end{equation}
Here the subscript identifies the angular channel.

An explicit bound on the convolution removes the remaining integral:
$\mathcal C(x)\le(2|x|+4)q(x)$. To derive it, use the Fourier transform
$\widehat q(\xi)=\int_{\R}e^{-i\xi x}q(x)\dd x=\pi\tanh(\pi\xi/2)/\xi$. For $x\ne0$, Fourier inversion gives $\mathcal C^{\prime\prime}(x)=2x/\sinh x$ since $-\xi^2\widehat q(\xi)^2=\pi^2(\operatorname{sech}^2(\pi\xi/2)-1)$ and the constant contributes only at zero. Integrating twice, using $\mathcal C(x)\to0$ at infinity, gives for $x>0$
\begin{equation}
 \mathcal C(x)=2\int_x^\infty (r-x)r/\sinh r\,\mathrm dr
     =4\sum_{n\ge1,\,n\text{ odd}} e^{-nx}(x/n^2+2/n^3).
\end{equation}
Termwise comparison with
$q(x)=2\sum_{n\ge1,\,n\text{ odd}}e^{-nx}/n$ proves the claimed
bound. In either parity $L(t,t')\ge \zeta_t \zeta_{t'} q(t-t')/\pi$.
We therefore obtain the following explicit bound for the kernel part
that must be added in the Schur test:
\begin{equation}\label{pos:remainder}
 (W-L)_+(t,t')\le R(t,t'):=
 \frac{\zeta_t \zeta_{t'}}{\pi}q(t-t')
 \left[\frac{|t-t'|+2}{2\pi}I_\kappa(t,t')-1\right]_+ .
\end{equation}
The positive part here is taken at each pair of momenta; it is not the
positive spectral part of an operator. In particular,
$|L-W|\le L-W+2R$. The positive part in $R$ vanishes on
$|t-t'|\le1$, so its row integral avoids the logarithmic singularity
of the angular kernel. It can consequently be bounded by direct
one-dimensional upper sums over intervals.

A constant weight suffices for $\kappa=+1$. For $\kappa=-1$ we
start with the normalized profile corresponding to $1-1/\epsilon_p$.
It approaches one at large momentum but vanishes at the origin.
The additive term keeps the weight positive there. The two numerical
coefficients were chosen to improve the minimum in \eqref{pos:schur}.
Only the resulting inequality is needed. With $p=e^t$ we take
\begin{equation}\label{pos:weights}
 \omega_{-1}(t)=\sqrt{\epsilon_p/p}(1-\epsilon_p^{-1})(1+0.069/\epsilon_p)+0.0122/\epsilon_p,\qquad\omega_{+1}(t)=1 .
\end{equation}
In a fixed channel we write $\omega(t)=\omega_\kappa(t)$.
The script \verb|jh_one_remainder.py| bounds the row integral
$2R\omega$ before division by the weight. Its output applies to every
point in each cell $|t-t_n|\le1/256$, where $t_n=n/128$ and $|n|\le8192$.
For the shift $t'-t$ it sums both signs of panels with midpoint $i/128$
and radius $1/256$, $128\le i\le4608$. On each panel the prefactor
$q$ is bounded by its value at the smaller absolute endpoint. The
positive part is bounded using the larger absolute endpoint for the
numerator and the largest values of $e^{-t}$ and $e^{-t'}$ on the
rectangle. For $\zeta$ and $\zeta\omega$, one-variable interval
bounds on the expanded ranges suffice. In particular,
\begin{equation}
 \widetilde A_t \omega_{-1}(t)=\sqrt{(1+1/\epsilon_p)/2}\,(1-1/\epsilon_p)(1+0.069/\epsilon_p)+0.0122\,\widetilde A_t/\epsilon_p.
\end{equation}
The omitted shift region is contained in $|x|>36$. Using
$\zeta\omega\le1.1$, $I_\kappa\le2$ and $q(x)\le3e^{-|x|}$ bounds its
contribution, before multiplication by $2\zeta_t/\pi$, by
$6.6(39)e^{-36}/\pi<10^{-12}$. All other bounds use outward-rounded
binary64 intervals, with mpmath intervals for the initial exponential
and angular-kernel evaluations. Outward rounding moves the endpoints
away from the interval interior so that rounding errors are included
in the bounds. The fewer than $10^4$ nonnegative summands justify a
relative summation allowance of $10^{-11}$. Thus the output is an
\emph{enclosure}: an upper bound valid for the exact row integral
throughout each complete centered cell.

We next control the momenta outside the finite grid analytically.
For $t\ge64$, $t'=t+x$ and $|x|\le t/2$, both momenta have logarithm at least 32. Put $\delta=e^{-32}$. The definitions then give $\zeta_t,\zeta_{t+x}\le(1+2\delta)/\sqrt2$, $1-2\delta\le \omega(t),\omega(t+x)\le1+2\delta$ and $I_\kappa\le1+2\delta$. Write $\tau=2\pi/(1+2\delta)-2$. The positive part in the row bound vanishes for $|x|\le \tau$. For $|x|\ge \tau$ use $q(x)\le 2 e^{-|x|}/(1-e^{-2\tau})$. The interior contribution to $2R\omega/\omega$ is at most
\begin{equation}
 \frac{1.0001}{\pi}\frac{4(1+2\delta)}{2\pi}
 \frac{e^{-\tau}}{1-e^{-2\tau}}.
\end{equation}
On $|x|>t/2$ the contribution is below $10^{-10}$, by $\zeta_t(\zeta\omega)_{t+x}/\omega(t)\le1.2$, $I_\kappa\le2$ and $q(x)\le3e^{-|x|}$. Together these give $2R\omega/\omega<0.00281$ on $t\ge64$. For $t\le-64$, $\zeta_t\le e^{t/2}$, $\omega(t)>0.008$ and $\zeta\omega\le1.1$. Using $I_\kappa\le2$, the support $|x|>1$ and $q(x)\le3 e^{-|x|}$ gives $2R\omega/\omega<10^{-10}$ throughout the left tail.

\subsection{The signed row outside the numerical interval}\label{pos:tails}
The remainder has now been bounded. We also need the signed row itself
outside the numerical interval, where the coefficients approach simple
limits. We use the weights in \eqref{pos:weights}.
In either channel the weight stays away from zero and tends to one
at high momentum: $0.006\leq \omega\leq2$ and
$|\omega(t)-1|\leq6e^{-t/2}$. For the $\kappa=-1$ channel, its base factor is
$(p_t/\epsilon(t))^{3/2}\epsilon(t)/(1+\epsilon(t))\leq1$ and is at least $1/2$ when
$\epsilon(t)\geq2$, as is also seen from the original expression. When
$\epsilon(t)\leq2$, the additive term is at least $0.0061$. For $t\geq0$,
the difference of the base from one is at most
$(3/2)(1-p_t/\epsilon(t))+1/(1+\epsilon(t))\leq(5/2)e^{-t}$.
Put $L_0(x)=Q_0(\cosh x)/\pi$, $\rho_t=e^{-t/2}$.
Then $\|L_0\|_1=\pi/2$, $\int L_0(x)e^{-x/2}\,\mathrm dx=2$.
For the normalized kernels $L,P,G$, write
$G(t,t')=P(t,t')\theta(t,t')$ and
$\theta(t,t')=\epsilon(t')/(\epsilon(t)+\epsilon(t'))$. Their high-momentum limits are homogeneous
kernels, indicated by the subscript $\infty$. They are obtained by
setting $\widetilde A=\widetilde B=1/\sqrt2$ and
$\theta_\infty(t,t')=p_{t'}/(p_t+p_{t'})$.
For $K=L,P,G$, with or without transposition, $|K(t,t')|\leq \xi_t\xi_{t'} L_0(t-t')$ and $|K_\infty(t,t')|\leq L_0(t-t')$. Further
\begin{equation}
 |K(t,t')-K_\infty(t,t')|\leq 6(\rho_t+\rho_{t'})L_0(t-t').
\end{equation}
The difference is controlled by
$|\widetilde A_t-1/\sqrt2|,|\widetilde B_t-1/\sqrt2|\leq 2\rho_t$,
while the error in $\theta$ is at most
$\min(1,2/(p_t+p_{t'}))\leq2\rho_t$. Integrating these coefficient
bounds gives, with $\mathbf 1(t)=1$,
\begin{equation}
 |(K\omega)(t)-(K_\infty\mathbf 1)(t)|<55\rho_t .
\end{equation}
Indeed the sum of the errors is bounded by
$[12(\pi/2+2)+12]\rho_t$. The quadratic term requires two successive
kernel integrations. Their combined error satisfies
$|K_1K_2\omega-K_{1,\infty}K_{2,\infty}\mathbf 1|<180\rho_t$:
the intermediate function is bounded by $\pi$, giving
$[6\pi(\pi/2+2)+110]\rho_t$.
At $t\geq64$ we have $\omega(t)\geq0.99$, so division by the
weight gives
\begin{equation}
 |(I-L+W)\omega/\omega-\Phi_1(0)|\leq260\rho_t .
\end{equation}
Here $W=(PG^*+GP^*)/2$ and
$\Phi_1(0)=1-(\pi/2+2/\pi)/2+(\pi/2-2/\pi)^2/8$.
At low momentum, $t\leq-64$, the interactions are small because of
the outer coefficient $\xi_t\leq e^{t/2}$. Together with
$\|L_0\|_1=\pi/2$ and $\omega\geq0.006$, this gives
\begin{equation}
 |(I-L+W)\omega/\omega-1|\leq1400 e^{t/2}.
\end{equation}

\subsection{Integration weights and control between grid points}\label{pos:quadrature}
Inside the finite interval, each kernel integral is evaluated by
interpolating its smooth factors while keeping the angular kernel in
the integration weight. Use $h=1/32$, shifts $x=kh$, and the
four-point Lagrange stencil $-1,0,1,2$ relative to the left endpoint
of each cell. The interpolant is the cubic polynomial through these
four values. Integrate it with the positive measure
$q_i(x)\,\mathrm dx/\pi$ on $[-32,32]$. The resulting weights are
symmetric and occupy indices $-1025,\ldots,1025$.

The Lebesgue constant measures how much interpolation can amplify
errors in the four input values. On the central interval of this
stencil it is $5/4$: the two end coefficients are negative and their
combined absolute value is $y(1-y)/2$, $y\in[0,1]$.
Consequently the sum of the absolute integration weights for $q_i/\pi$
is at most $5\|q_i\|_1/(4\pi)$.

The routine \path{jh_one_weights.py} computes binary64 approximations
to these scalar weights. On $x>0$ it uses 28-point Gauss--Legendre
integration in each cell away from zero. The first cell, containing
the logarithmic singularity, is split into successively halved panels
down to $2^{-60}$. The negative-axis contribution follows by symmetry.
For $0<x\leq 2^{-60}$, $q_i(x)\leq q_0(x)\leq\log(3/x)$, so the
error from the omitted interval, summed in absolute value over all
scalar weights (the $\ell^1$ error), is at most
$ [5/(2\pi)]2^{-60}(1+\log(3\,2^{60}))$.
To bound the Gauss error, we continue the integrand to a complex
ellipse around each real integration panel. On the Bernstein ellipse
of parameter two, whose foci are the panel endpoints,
$\Re x\geq(7/8)2^{-60}$ and
$|q_i(x)|\leq q_0(\Re x)<43$, by the positive exponential series.
The stencil coordinate $y=x/h-n$ has $-1/8\leq\Re y\leq 9/8$ and
$|\Im y|\leq 3/8$ on the ellipse over cell $n$ or any subpanel thereof.
Each Lagrange cardinal polynomial is bounded there by eight (in its
three-factor product divided by the product of the node spacings,
each numerator factor is smaller than $2.2$ and the denominator is
at least two). On a real panel of length $d_0$, exactness through
degree $55$ and a Chebyshev series bound give a Gauss error at most
$8d_0\,(43\cdot 8/\pi)2^{-56}$ per cardinal polynomial.
Summing in $\ell^1$ over four polynomials and all panels
($\sum d_0<64$) gives an error below $3.2\cdot10^{-12}$.
Each Gauss node is located in an interval on whose endpoints the
Legendre polynomial $P_{28}$ has opposite signs. High-precision
interval arithmetic then bounds the Gauss weights and the finite
scalar sums. The code checks that rounding the final weights to
binary64 adds less than $10^{-13}$ in $\ell^1$ for either array.
Thus $10^{-10}$ bounds the total error per array, including numerical
integration and rounding.

\paragraph{Derivative bounds for the smooth factors.}
The interpolation error is controlled by derivatives on the real
momentum axis. Convenient bounds on those derivatives follow by
allowing logarithmic momentum to be complex. Write $d_*=3/4$ and
continue the standard coefficients to $|\Im t|\leq d_*$ on the
principal branches. With $p=e^t$ we have $\Re \epsilon_p\geq1$, $|\epsilon_p|\geq\max(1,|p|)$, and
$|\arg \epsilon_p|\leq |\Im t|$. In particular the normalized coefficients
$\widetilde A=(p/\epsilon_p)^{1/2}[(1+1/\epsilon_p)/2]^{1/2}$ and
$\widetilde B=(p/\epsilon_p)^{1/2}[(1-1/\epsilon_p)/2]^{1/2}$ satisfy $|\widetilde A|\leq1$ and
$|\widetilde B|\leq 1/\sqrt 2$; for the latter, $|1-1/\epsilon_p|\leq1$ follows directly
from $\Re \epsilon_p\geq1$. Use the analytic branch of $\widetilde B$ given by
$\widetilde B=(p/\epsilon_p)^{1/2}p/[2\epsilon_p((1+1/\epsilon_p)/2)^{1/2}]$. Also
$|(\epsilon_p/p)^{1/2}(1-1/\epsilon_p)|=|p^{3/2}/[\epsilon_p^{1/2}(\epsilon_p+1)]|\leq\min(1,|p|^{3/2})$.
Here the strip norm is the supremum of the absolute value throughout
the complex strip. For the $\kappa=-1$ weight the preceding bounds give
$\|\omega\|_{\rm strip}\leq1.082$. For $\omega=1$ take
$\|\omega\|_{\rm strip}=1$.

The fraction $\epsilon(t')/(\epsilon(t')+\epsilon(t))$ is at most one in modulus when one
variable is real and the other in the strip, or when both have the
same imaginary part. In each case $\epsilon(t'),\epsilon(t)$ have phase difference
less than $\pi/2$. Translating a convolution to $t'=t+x$ for real $x$
thus analytically continues its output to the same strip. Put
$c_{L}=(\pi^2/2+2)/\pi<2.208$ and $c_{P}=c_{L}/\sqrt{2}<1.562$.
For a function whose absolute value throughout the strip is bounded
by $B$, application of the Coulomb kernel gives a bound $c_{L} B$.
Each of the two mixed kernels, or its adjoint, gives a bound $c_{P} B$. Each kernel is a sum of two angular terms. The corresponding analytic
coefficient products, including the energy fraction where present,
have absolute values bounded by $1$ for the Coulomb kernel and
$1/\sqrt{2}$ for a mixed kernel. Applying these bounds successively
to the terms in the exact signed row gives $\|\mathcal A_1\omega\|_{\rm strip}\leq(1+c_{L}+c_{P}^2)\|\omega\|_{\rm strip}$.

Cauchy's estimate converts the strip bound into a bound on the fourth
derivative. Inserting it into the cubic-interpolation remainder on
each shift cell bounds the error of each smooth factor by
$(h/d_*)^4$ times its strip bound.
Indeed the maximum of $|(y+1)y(y-1)(y-2)|$ on $[0,1]$ is $9/16$.
For a product of two mixed kernels, separate the errors of the two
successive integrations. First keep one integration exact in the error
analysis; the contribution from the other is bounded by
$c_{P}^2\|\omega\|_{\rm strip}(h/d_*)^4$. Propagating the inner
integration error through the outer interpolation weights adds at most
$(5/4)c_{P}^2\|\omega\|_{\rm strip}(h/d_*)^4$. The combined
interpolation error in the signed row is therefore at most
\begin{equation}
 (c_{L}+(9/4)c_{P}^2)\|\omega\|_{\rm strip}(h/d_*)^4.
\end{equation}
The omitted shift tails cost at most $c_{\mathrm{tail}}\|\omega\|_{\rm strip}$
for one map, $c_{\mathrm{tail}}=12e^{-32}/\pi$, using
$q_0,q_1\leq 3e^{-|x|}$ on the tail; for a product this bound is
multiplied by at most $(9/4)c_{P}$. The errors in the scalar weights are added separately. Finally, the
row must be controlled between the momentum grid points as well as
at the points themselves. Linear interpolation on the uniform grid
$h_t=1/128$, together with the second-derivative bound, gives an
additional absolute error of at most
$(1+c_{L}+c_{P}^2)\|\omega\|_{\rm strip}h_t^2/(4d_*^2)$.
All derivative estimates are applied to the smooth signed row. The
absolute value required by the Schur test is handled through the
separate remainder bound, so it need not be differentiated.

\subsection{The finite calculation and all remaining errors}\label{pos:arithmetic}
The script \path{jh_one_signed.py} evaluates the signed row by two
successive one-dimensional integrations. Put $r_\omega=P^*\omega$
and $v_\omega=G^*\omega$. The row is then
$\omega-L\omega+(Gr_\omega+Pv_\omega)/2$. In forming an adjoint,
the two kernel arguments are interchanged; the energy fraction must
be interchanged accordingly. The angular dependence has already been
integrated analytically.

The grid for the outer momentum has $h_t=1/128$ and centers from
$-64$ to $64$. The integration grid for momentum shifts has spacing
$h=1/32$ and uses the cubic interpolation described above. The grids
are aligned. The intermediate functions are evaluated at the additional
$1025$ shift nodes in each direction, and the input data are extended
once more by the same amount. Every interpolation therefore uses
available data, without extrapolation.

All error bounds in this calculation are absolute errors in the signed
row before division by the weight. The derivative estimates above give
less than $0.000026$ for the two convolution stages and less than
$0.000167$ for linear interpolation of the exact row in $t$. For
each centered cell we use the minimum of the values at its center and
its two neighbours, then subtract the error allowances. This supplies
a lower bound over the entire cell.

The scalar-weight errors and the omitted shift tails together contribute
less than $10^{-8}$. In detail, each scalar weight vector has total
absolute ($\ell^1$) error below $10^{-10}$. Perturbing the two
vectors in one integration therefore costs at most
$2\cdot10^{-10}$ times the supremum norm of the input. Propagation
through the next integration is controlled by $c_{L},c_{P}$ and by the
interpolation norm $5/4$ derived above.

The remaining errors come from finite-precision arithmetic. Interval
evaluations of $\epsilon(t),\widetilde A_t,\widetilde B_t,\omega(t)$ at each grid
point are first converted to binary64 data. Before using the binary
midpoint, the script checks that the interval's relative width is below
$1.1\cdot10^{-14}$. All energies in the fractions are positive.
Relative errors below $2\cdot10^{-14}$ in the two energies produce
an absolute error below $10^{-13}$ in
$\epsilon(t')/(\epsilon(t')+\epsilon(t))$, including the roundoff from addition and division.

For the $2051$-term accumulation in each integration, the absolute
summation roundoff is at most $3\cdot10^{-13}$ times the sum of the
absolute exact summands. The script checks that the sums of absolute
scalar weights are below $2.1$ and $0.9$. Together with
$|\widetilde A_t|,|\widetilde B_t|\leq1$, $|\omega|\leq1.082$,
this bounds the sum of absolute summands by $3.25$ in each first-stage
integration. The intermediate functions have magnitude less than
$3.3$. In the final product, the sum of absolute terms before the
factor $1/2$ is less than $20$. Even allowing $10^{-11}$ absolute
error in each first-stage output, propagation with these weight bounds
and all remaining products, divisions and additions contributes less
than $10^{-8}$ to the final signed row.

These estimates assume IEEE binary64 arithmetic with gradual underflow.
The implementation subtracts $0.00025$ to cover the arithmetic errors,
the analytic integration and interpolation errors above, and the final
subtraction.

\begin{figure}[htbp]\centering\small
\setlength{\unitlength}{1pt}
\begin{picture}(390,148)
\put(0,137){Cell lower bound in units of $10^{-3}$}
\put(387,1){\makebox(0,0)[r]{$t$}}

\put(29.000,21.000){\line(1,0){150}}
\put(29.000,21.000){\line(0,1){96}}
\put(104.000,119.000){\makebox(0,0){$\kappa=-1$}}
\put(25.000,25.000){\makebox(0,0)[r]{1.6}}
\put(27.000,25.000){\line(1,0){2}}
\put(25.000,41.000){\makebox(0,0)[r]{2}}
\put(27.000,41.000){\line(1,0){2}}
\put(25.000,61.000){\makebox(0,0)[r]{2.5}}
\put(27.000,61.000){\line(1,0){2}}
\put(25.000,81.000){\makebox(0,0)[r]{3}}
\put(27.000,81.000){\line(1,0){2}}
\put(25.000,101.000){\makebox(0,0)[r]{3.5}}
\put(27.000,101.000){\line(1,0){2}}
\put(29.000,25.000){\multiput(0,0)(5,0){30}{\line(1,0){2}}}
\put(29.000,18.000){\line(0,1){3}}
\put(29.000,10.000){\makebox(0,0){0}}
\put(66.500,18.000){\line(0,1){3}}
\put(66.500,10.000){\makebox(0,0){0.5}}
\put(104.000,18.000){\line(0,1){3}}
\put(104.000,10.000){\makebox(0,0){1}}
\put(141.500,18.000){\line(0,1){3}}
\put(141.500,10.000){\makebox(0,0){1.5}}
\put(179.000,18.000){\line(0,1){3}}
\put(179.000,10.000){\makebox(0,0){2}}
{\color[rgb]{0.02,0.30,0.48}\linethickness{0.8pt}
\qbezier(29.00,104.91)(30.17,100.03)(31.34,95.15)
\qbezier(31.34,95.15)(32.52,90.82)(33.69,86.49)
\qbezier(33.69,86.49)(34.86,82.68)(36.03,78.86)
\qbezier(36.03,78.86)(37.20,75.53)(38.38,72.20)
\qbezier(38.38,72.20)(39.55,69.31)(40.72,66.43)
\qbezier(40.72,66.43)(41.89,63.96)(43.06,61.49)
\qbezier(43.06,61.49)(44.23,59.41)(45.41,57.33)
\qbezier(45.41,57.33)(46.58,55.60)(47.75,53.88)
\qbezier(47.75,53.88)(48.92,52.48)(50.09,51.08)
\qbezier(50.09,51.08)(51.27,49.95)(52.44,48.82)
\qbezier(52.44,48.82)(53.61,47.90)(54.78,46.98)
\qbezier(54.78,46.98)(55.95,46.32)(57.12,45.66)
\qbezier(57.12,45.66)(58.30,45.23)(59.47,44.81)
\qbezier(59.47,44.81)(60.64,44.60)(61.81,44.39)
\qbezier(61.81,44.39)(62.40,44.36)(62.98,44.33)
\qbezier(62.98,44.33)(63.57,44.35)(64.16,44.37)
\qbezier(64.16,44.37)(65.33,44.53)(66.50,44.69)
\qbezier(66.50,44.69)(67.67,45.00)(68.84,45.32)
\qbezier(68.84,45.32)(70.02,45.77)(71.19,46.23)
\qbezier(71.19,46.23)(72.36,46.80)(73.53,47.38)
\qbezier(73.53,47.38)(74.70,48.06)(75.88,48.74)
\qbezier(75.88,48.74)(77.05,49.51)(78.22,50.28)
\qbezier(78.22,50.28)(79.39,51.13)(80.56,51.98)
\qbezier(80.56,51.98)(81.73,52.89)(82.91,53.81)
\qbezier(82.91,53.81)(84.08,54.78)(85.25,55.74)
\qbezier(85.25,55.74)(86.42,56.75)(87.59,57.76)
\qbezier(87.59,57.76)(88.77,58.80)(89.94,59.84)
\qbezier(89.94,59.84)(91.11,60.91)(92.28,61.97)
\qbezier(92.28,61.97)(93.45,63.05)(94.62,64.13)
\qbezier(94.62,64.13)(95.80,65.22)(96.97,66.30)
\qbezier(96.97,66.30)(98.14,67.39)(99.31,68.47)
\qbezier(99.31,68.47)(100.48,69.55)(101.66,70.63)
\qbezier(101.66,70.63)(102.83,71.70)(104.00,72.76)
\qbezier(104.00,72.76)(105.17,73.82)(106.34,74.87)
\qbezier(106.34,74.87)(107.52,75.89)(108.69,76.92)
\qbezier(108.69,76.92)(109.86,77.93)(111.03,78.93)
\qbezier(111.03,78.93)(112.20,79.91)(113.38,80.88)
\qbezier(113.38,80.88)(114.55,81.82)(115.72,82.77)
\qbezier(115.72,82.77)(116.89,83.68)(118.06,84.59)
\qbezier(118.06,84.59)(119.23,85.46)(120.41,86.33)
\qbezier(120.41,86.33)(121.58,87.17)(122.75,88.01)
\qbezier(122.75,88.01)(123.92,88.80)(125.09,89.60)
\qbezier(125.09,89.60)(126.27,90.36)(127.44,91.11)
\qbezier(127.44,91.11)(128.61,91.83)(129.78,92.54)
\qbezier(129.78,92.54)(130.95,93.22)(132.12,93.89)
\qbezier(132.12,93.89)(133.30,94.52)(134.47,95.16)
\qbezier(134.47,95.16)(135.64,95.75)(136.81,96.34)
\qbezier(136.81,96.34)(137.98,96.89)(139.16,97.44)
\qbezier(139.16,97.44)(140.33,97.95)(141.50,98.46)
\qbezier(141.50,98.46)(142.67,98.93)(143.84,99.40)
\qbezier(143.84,99.40)(145.02,99.83)(146.19,100.26)
\qbezier(146.19,100.26)(147.36,100.65)(148.53,101.04)
\qbezier(148.53,101.04)(149.70,101.39)(150.88,101.74)
\qbezier(150.88,101.74)(152.05,102.06)(153.22,102.38)
\qbezier(153.22,102.38)(154.39,102.66)(155.56,102.94)
\qbezier(155.56,102.94)(156.73,103.18)(157.91,103.43)
\qbezier(157.91,103.43)(159.08,103.64)(160.25,103.85)
\qbezier(160.25,103.85)(161.42,104.03)(162.59,104.21)
\qbezier(162.59,104.21)(163.77,104.36)(164.94,104.51)
\qbezier(164.94,104.51)(166.11,104.63)(167.28,104.75)
\qbezier(167.28,104.75)(168.45,104.84)(169.62,104.93)
\qbezier(169.62,104.93)(170.80,105.00)(171.97,105.06)
\qbezier(171.97,105.06)(173.14,105.10)(174.31,105.14)
\qbezier(174.31,105.14)(175.48,105.15)(176.66,105.17)
\qbezier(176.66,105.17)(177.83,105.16)(179.00,105.15)
\put(62.984,44.333){\circle*{4}}
}
\put(230.000,21.000){\line(1,0){150}}
\put(230.000,21.000){\line(0,1){96}}
\put(305.000,119.000){\makebox(0,0){$\kappa=+1$}}
\put(226.000,25.000){\makebox(0,0)[r]{1.6}}
\put(228.000,25.000){\line(1,0){2}}
\put(226.000,41.000){\makebox(0,0)[r]{2}}
\put(228.000,41.000){\line(1,0){2}}
\put(226.000,61.000){\makebox(0,0)[r]{2.5}}
\put(228.000,61.000){\line(1,0){2}}
\put(226.000,81.000){\makebox(0,0)[r]{3}}
\put(228.000,81.000){\line(1,0){2}}
\put(226.000,101.000){\makebox(0,0)[r]{3.5}}
\put(228.000,101.000){\line(1,0){2}}
\put(230.000,25.000){\multiput(0,0)(5,0){30}{\line(1,0){2}}}
\put(230.000,18.000){\line(0,1){3}}
\put(230.000,10.000){\makebox(0,0){5}}
\put(280.000,18.000){\line(0,1){3}}
\put(280.000,10.000){\makebox(0,0){7}}
\put(330.000,18.000){\line(0,1){3}}
\put(330.000,10.000){\makebox(0,0){9}}
\put(380.000,18.000){\line(0,1){3}}
\put(380.000,10.000){\makebox(0,0){11}}
{\color[rgb]{0.02,0.30,0.48}\linethickness{0.8pt}
\qbezier(230.00,105.79)(230.78,101.81)(231.56,97.83)
\qbezier(231.56,97.83)(232.34,94.18)(233.12,90.52)
\qbezier(233.12,90.52)(233.91,87.16)(234.69,83.80)
\qbezier(234.69,83.80)(235.47,80.72)(236.25,77.64)
\qbezier(236.25,77.64)(237.03,74.82)(237.81,72.01)
\qbezier(237.81,72.01)(238.59,69.43)(239.38,66.86)
\qbezier(239.38,66.86)(240.16,64.51)(240.94,62.17)
\qbezier(240.94,62.17)(241.72,60.04)(242.50,57.90)
\qbezier(242.50,57.90)(243.28,55.97)(244.06,54.03)
\qbezier(244.06,54.03)(244.84,52.28)(245.62,50.53)
\qbezier(245.62,50.53)(246.41,48.95)(247.19,47.37)
\qbezier(247.19,47.37)(247.97,45.95)(248.75,44.52)
\qbezier(248.75,44.52)(249.53,43.25)(250.31,41.98)
\qbezier(250.31,41.98)(251.09,40.84)(251.88,39.70)
\qbezier(251.88,39.70)(252.66,38.69)(253.44,37.68)
\qbezier(253.44,37.68)(254.22,36.79)(255.00,35.90)
\qbezier(255.00,35.90)(255.78,35.12)(256.56,34.34)
\qbezier(256.56,34.34)(257.34,33.65)(258.12,32.97)
\qbezier(258.12,32.97)(258.91,32.38)(259.69,31.79)
\qbezier(259.69,31.79)(260.47,31.29)(261.25,30.78)
\qbezier(261.25,30.78)(262.03,30.36)(262.81,29.94)
\qbezier(262.81,29.94)(263.59,29.58)(264.38,29.23)
\qbezier(264.38,29.23)(265.16,28.94)(265.94,28.66)
\qbezier(265.94,28.66)(266.72,28.43)(267.50,28.21)
\qbezier(267.50,28.21)(268.28,28.04)(269.06,27.87)
\qbezier(269.06,27.87)(269.84,27.75)(270.62,27.63)
\qbezier(270.62,27.63)(271.41,27.56)(272.19,27.48)
\qbezier(272.19,27.48)(272.97,27.45)(273.75,27.42)
\qbezier(273.75,27.42)(273.95,27.42)(274.14,27.42)
\qbezier(274.14,27.42)(274.73,27.43)(275.31,27.44)
\qbezier(275.31,27.44)(276.09,27.48)(276.88,27.52)
\qbezier(276.88,27.52)(277.66,27.60)(278.44,27.67)
\qbezier(278.44,27.67)(279.22,27.77)(280.00,27.87)
\qbezier(280.00,27.87)(280.78,27.99)(281.56,28.12)
\qbezier(281.56,28.12)(282.34,28.27)(283.12,28.42)
\qbezier(283.12,28.42)(283.91,28.58)(284.69,28.75)
\qbezier(284.69,28.75)(285.47,28.93)(286.25,29.12)
\qbezier(286.25,29.12)(287.03,29.32)(287.81,29.52)
\qbezier(287.81,29.52)(288.59,29.73)(289.38,29.94)
\qbezier(289.38,29.94)(290.16,30.17)(290.94,30.39)
\qbezier(290.94,30.39)(291.72,30.62)(292.50,30.85)
\qbezier(292.50,30.85)(293.28,31.10)(294.06,31.34)
\qbezier(294.06,31.34)(294.84,31.58)(295.62,31.83)
\qbezier(295.62,31.83)(296.41,32.08)(297.19,32.34)
\qbezier(297.19,32.34)(297.97,32.59)(298.75,32.85)
\qbezier(298.75,32.85)(299.53,33.11)(300.31,33.37)
\qbezier(300.31,33.37)(301.09,33.63)(301.88,33.89)
\qbezier(301.88,33.89)(302.66,34.15)(303.44,34.41)
\qbezier(303.44,34.41)(304.22,34.67)(305.00,34.93)
\qbezier(305.00,34.93)(305.78,35.20)(306.56,35.46)
\qbezier(306.56,35.46)(307.34,35.72)(308.12,35.98)
\qbezier(308.12,35.98)(308.91,36.23)(309.69,36.49)
\qbezier(309.69,36.49)(310.47,36.75)(311.25,37.00)
\qbezier(311.25,37.00)(312.03,37.26)(312.81,37.51)
\qbezier(312.81,37.51)(313.59,37.76)(314.38,38.00)
\qbezier(314.38,38.00)(315.16,38.25)(315.94,38.49)
\qbezier(315.94,38.49)(316.72,38.74)(317.50,38.98)
\qbezier(317.50,38.98)(318.28,39.21)(319.06,39.45)
\qbezier(319.06,39.45)(319.84,39.68)(320.62,39.91)
\qbezier(320.62,39.91)(321.41,40.14)(322.19,40.37)
\qbezier(322.19,40.37)(322.97,40.59)(323.75,40.81)
\qbezier(323.75,40.81)(324.53,41.03)(325.31,41.24)
\qbezier(325.31,41.24)(326.09,41.46)(326.88,41.67)
\qbezier(326.88,41.67)(327.66,41.87)(328.44,42.08)
\qbezier(328.44,42.08)(329.22,42.28)(330.00,42.48)
\qbezier(330.00,42.48)(330.78,42.68)(331.56,42.87)
\qbezier(331.56,42.87)(332.34,43.06)(333.12,43.25)
\qbezier(333.12,43.25)(333.91,43.44)(334.69,43.62)
\qbezier(334.69,43.62)(335.47,43.80)(336.25,43.98)
\qbezier(336.25,43.98)(337.03,44.15)(337.81,44.33)
\qbezier(337.81,44.33)(338.59,44.49)(339.38,44.66)
\qbezier(339.38,44.66)(340.16,44.83)(340.94,44.99)
\qbezier(340.94,44.99)(341.72,45.15)(342.50,45.30)
\qbezier(342.50,45.30)(343.28,45.46)(344.06,45.61)
\qbezier(344.06,45.61)(344.84,45.76)(345.62,45.90)
\qbezier(345.62,45.90)(346.41,46.05)(347.19,46.19)
\qbezier(347.19,46.19)(347.97,46.32)(348.75,46.46)
\qbezier(348.75,46.46)(349.53,46.59)(350.31,46.73)
\qbezier(350.31,46.73)(351.09,46.85)(351.88,46.98)
\qbezier(351.88,46.98)(352.66,47.11)(353.44,47.23)
\qbezier(353.44,47.23)(354.22,47.35)(355.00,47.47)
\qbezier(355.00,47.47)(355.78,47.58)(356.56,47.70)
\qbezier(356.56,47.70)(357.34,47.81)(358.12,47.92)
\qbezier(358.12,47.92)(358.91,48.02)(359.69,48.13)
\qbezier(359.69,48.13)(360.47,48.23)(361.25,48.33)
\qbezier(361.25,48.33)(362.03,48.43)(362.81,48.53)
\qbezier(362.81,48.53)(363.59,48.62)(364.38,48.72)
\qbezier(364.38,48.72)(365.16,48.81)(365.94,48.90)
\qbezier(365.94,48.90)(366.72,48.98)(367.50,49.07)
\qbezier(367.50,49.07)(368.28,49.15)(369.06,49.24)
\qbezier(369.06,49.24)(369.84,49.32)(370.62,49.40)
\qbezier(370.62,49.40)(371.41,49.47)(372.19,49.55)
\qbezier(372.19,49.55)(372.97,49.62)(373.75,49.70)
\qbezier(373.75,49.70)(374.53,49.77)(375.31,49.84)
\qbezier(375.31,49.84)(376.09,49.91)(376.88,49.97)
\qbezier(376.88,49.97)(377.66,50.04)(378.44,50.10)
\qbezier(378.44,50.10)(379.22,50.17)(380.00,50.23)
\put(274.141,27.420){\circle*{4}}
}
\end{picture}
\caption{Lower bounds in the Schur test as functions of the cell
center $t$. The dots mark the minima over the full grid. The dashed
line marks $0.0016$. Lines connecting sampled values serve only to
guide the eye. Each panel shows a neighborhood of the minimum.}
\label{fig:rows}
\end{figure}
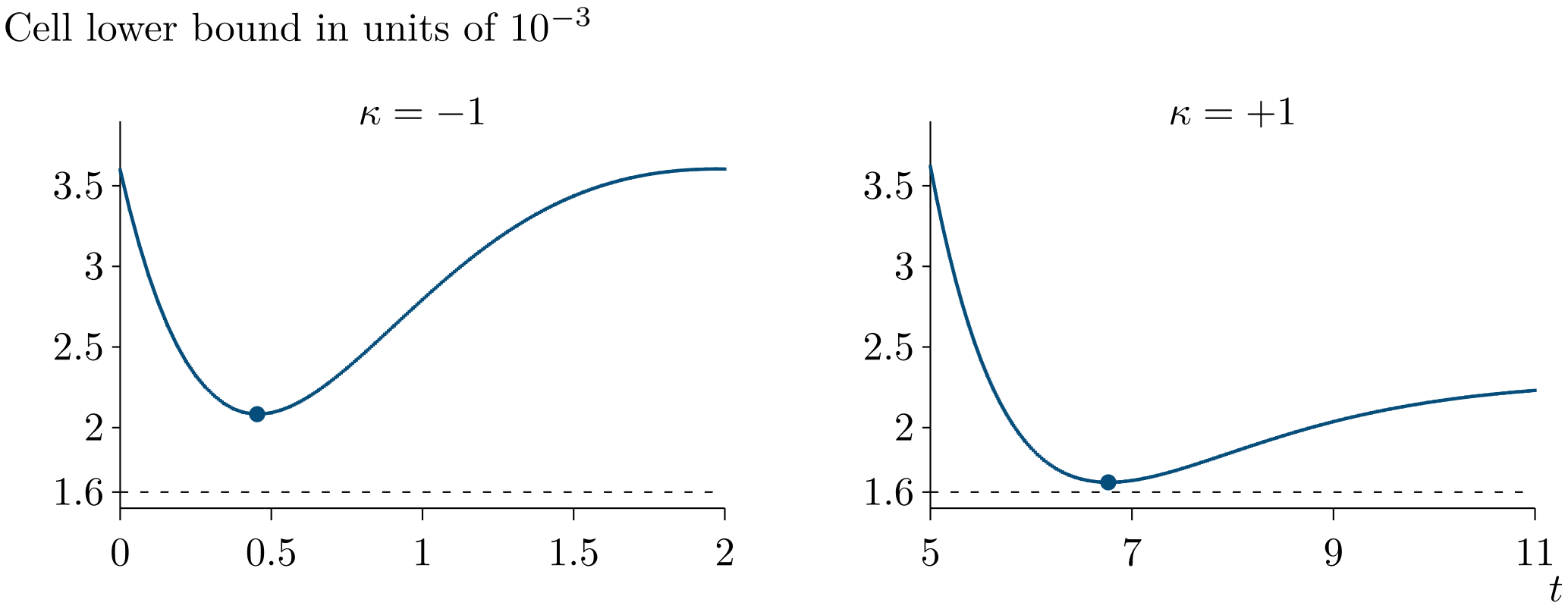

We can now form the normalized lower bound required by the Schur test.
The upper bound on $2R\omega$ holds throughout each cell. To divide by the weight safely, we use the upper bound
$\omega(t_n)+0.006$ on the cell about $t_n$; this follows from
$|\omega'|\leq1.082/(3/4)$ on the real line. After all the preceding
error allowances have been subtracted, the minimum lower bounds over
the compact interval are
\begin{equation}
\begin{array}{c|c|r}
\kappa&\text{lower bound}
   &\text{cell center}\\\hline
 -1&0.0020833&0.453125\\
 +1&0.0016605&6.765625
\end{array}
\end{equation}
The smaller bound exceeds $0.0016$ by only $6.05\cdot10^{-5}$
after rounding down. The allowance of $0.00025$ has already been
deducted in both channels. Figure~\ref{fig:rows} shows the two minima.

The analytic estimates outside this interval give more than $0.0025$
in both high-momentum tails and more than $0.999$ in both low-momentum
tails. Combining the grid-cell bounds with these exterior bounds proves
$\mathcal A_1\geq0.0016 I$ for both parities at $j=1/2$.

\subsection{Extending positivity to nearby and smaller couplings}\label{sec:interval}
Lemma~\ref{lem:quadratic} controls the higher channels, and the
preceding calculation controls the two lowest channels. Together they
give $\mathcal A_1\geq0.0016I$ in every partial wave. We can extend this result
without repeating the numerical integrations. For $Z\alpha=1+v$, $v\geq0$,
the exact identity
\begin{equation}
 \mathcal A_{1+v}=(1+v)\mathcal A_1-vI+(1+v)vW
\end{equation}
and \eqref{eq:eta} yield
\begin{equation}\label{eq:interval-margin}
 \mathcal A_{1+v}\geq[0.0016(1+v)-v-\eta(1+v)v]I.
\end{equation}
The coefficient remains strictly positive for $0\leq v\leq0.0015$;
at the right endpoint it exceeds $0.00008568$. To reach smaller
couplings, divide the normalized operator by the squared coupling.
Differentiation then removes the quadratic contribution, and
\eqref{eq:kato} gives
\begin{equation}\label{eq:scaled-monotonicity}
 \frac{\mathrm d}{\mathrm d(Z\alpha)}\left[(Z\alpha)^{-2}\mathcal A_{Z\alpha}\right]
 =\frac{Z\alpha L-2I}{(Z\alpha)^3}
 \leq-\frac{2-\pi Z\alpha/2}{(Z\alpha)^3}I<0,
 \qquad 0<Z\alpha<4/\pi.
\end{equation}
Thus $\mathcal A_{Z\alpha}\geq0.0016(Z\alpha)^2I$ for $0<Z\alpha\leq1$; at $Z\alpha=0$ one has $\mathcal A_0=I$.
Since $\epsilon\geq I$, these lower bounds also give strictly positive
energies in the original radial norm. Restoring the kinetic-energy
factors and the mass-dependent energy unit proves part~(i) of
Theorem~\ref{thm:main}.

\section{Negative trial energies near the stability threshold}\label{neg:section}
This appendix proves the negative-energy assertions of Theorem~\ref{thm:main}.
There are two related variational arguments. At the stability threshold,
we approach a limiting radial profile through admissible cutoff functions.
Below the threshold, a slightly faster decaying profile is itself an
admissible trial function. Both arguments use the combined energy density
\eqref{eq:local}, which retains the cancellation between the kinetic and
potential terms before numerical integration. For a fixed trial we
abbreviate $C_w,M_w,F_w,D_w,H_w$ by $C,M,F,D,H$.

The profile used at the critical coupling is
\begin{equation}\label{neg:test}
 v(t)=1-\frac{1}{\epsilon(t)}=\frac{p_t^2}{\epsilon(t)(\epsilon(t)+1)} .
\end{equation}
This profile tends to one as $t\to\infty$, so it does not give a trial
with finite kinetic energy. In particular, the kinetic and first-order
potential contributions cannot be integrated separately. The quantity
that remains finite is the integral of their combined expression
\eqref{eq:local}, including the second-order term. The cutoff argument
below shows that this finite limit is attained as a limit of admissible
variational energies.

Subsection~\ref{neg:sub} then proves negativity throughout a subcritical
interval using the single finite-kinetic-energy trial $f_\nu$.
We begin with the critical case, because it also supplies the kernel and
quadrature estimates needed for the regular trial.
\subsection{Removing the high-momentum cutoff}

The cutoff removes the large-momentum part that prevents the limiting
profile from having finite kinetic energy. Take a fixed smooth
$0\leq\chi\leq1$ equal to one on $(-\infty,1]$ and zero on $[2,\infty)$,
and set $w_L(t)=v(t)\chi(t/L)$, $L>1$. Each resulting trial has finite
kinetic energy. At low momentum, $v=O(p^2)$ also permits approximation by
trials supported away from $p=0$. We show that removing the cutoff
recovers the integral of the combined density:
\begin{equation}\label{neg:cutlimit}
 \lim_{L\to\infty}\J_{(Z\alpha)_*}[p^{-1}w_L(\log p)]
       =\int_{\R}\Lloc_1[v](t)\dd t.
\end{equation}
The large-momentum cancellation is most transparent in the homogeneous
part of the density. Replace $A_p,A_pK_pp,\epsilon(t)$ by
$2^{-1/2},2^{-1/2},p_t$ in \eqref{eq:local}. This gives \eqref{eq:homogeneous}.
For a kernel $K$, write $I_K=\int K$ and
$R_Kw=K*w-I_Kw$. The remainder measures the difference between the
convolution and its value on a locally constant profile. At the critical
coupling, $1-\lambda I_k/2+\lambda^2 I_d^2/8=0$, so the constant part
cancels and only these remainders remain:
\begin{equation}
 \Lloc_0[w]=-\tfrac\lambda2wR_kw+
       \tfrac{\lambda^2}{8}(d*w+I_dw)R_dw.
\end{equation}
These remainders can be controlled by the curvature of the profile.
For an even kernel $K$ with finite absolute second moment, symmetric
second differences give
\begin{equation}
 \|R_Kw\|_1\leq \tfrac12\|w''\|_1\int x^2|K(x)|\dd x .
\end{equation}
The estimate also applies to bounded $w$ with integrable second
derivative, which is the relevant situation here. Since $v',v''\in L^1$
and $\|(w_L-v)''\|_1\to0$, the $R_K$ factors converge in $L^1$.
The factors multiplying them are uniformly bounded and converge
pointwise. Consequently $\Lloc_0[w_L]\to\Lloc_0[v]$ in $L^1$.
It remains to control the difference between the massive and
homogeneous densities uniformly as the cutoff is removed. For
$t\geq60$, split the convolution integral into $|x|\leq t/2$ and its
complement. On the first part, all massive coefficients differ from
their massless values by $O(e^{-t/2})$, uniformly in $t'=t+x$; this includes
replacing $p_t/(\epsilon(t)+\epsilon(t'))$ by $1/(1+e^x)$. On the complement, the integrals
of both $q_i$ are $O(e^{-t/2})$. Since $|w_L|\leq1$, it follows that
$|\Lloc_1[w_L]-\Lloc_0[w_L]|=O(e^{-t/2})$ uniformly in $L$.
For $t\leq-40$, use the same split with $|x|\leq |t|/2$ and the bound
$|w_L|\leq v$. As detailed below, this gives
$|\Lloc_1[w_L]|+|\Lloc_0[w_L]|=O(e^t)$.
On compact $t$-intervals the coefficients and trials are uniformly
bounded. These integrable bounds justify dominated convergence and
complete the proof of \eqref{neg:cutlimit}.

\subsection{Enclosure of the limiting integral}

We enclose the limiting integral in the interval
\begin{equation}\label{neg:num}
 -0.000485 < \int_{\R}\Lloc_1[v](t)\dd t < -0.0004800 .
\end{equation}
An enclosure here means an interval guaranteed to contain the exact
integral. To establish it, we separately bound the omitted tails, the
quadrature error on the retained intervals, and the rounding error in
the finite calculation. This separation is necessary because the final
negative value is much smaller than the contributions that cancel.

\subsubsection*{Elementary kernel bounds}
For $x>0$, $z=e^{-x}$,
\begin{align}
 q_0(x)&=\log\frac{1+z}{1-z}
          =2\sum_{n\geq0}\frac{z^{2n+1}}{2n+1},\\
 q_1(x)&=\cosh(x)q_0(x)-1
       =\sum_{n\geq1}\left(\frac{1}{2n-1}+\frac{1}{2n+1}\right) z^{2n}.
\end{align}
These series give bounds both near the logarithmic singularity and in
the exponentially decaying tails. The kernels are even, with
$0\leq q_1\leq q_0$, $I_{q_0}=\pi^2/2$, $I_{q_1}=2$, $I_d<3$, and
$I_k<7$. For $|x|\geq1$, we use $q_0(x)\leq3e^{-|x|}$.

\subsubsection*{Outer tails}
First consider the high-momentum part omitted from the outer integral.
For $t\geq60$, write $\delta=e^{-t/2}$ and $t'=t+x$. On $|x|\leq t/2$, each $A_{p_{t'}},A_{p_{t'}}K_{p_{t'}}p_{t'},v(t')$ differs from its limit by at most $\delta$, and $p_t/(\epsilon(t)+\epsilon(t'))$ differs from $(1+e^x)^{-1}$ by at most $\delta$. Moreover $\int_{|x|>t/2}k(x)\dd x\leq12\delta$. The limiting values of $C_v,M_v,F_v$ are $I_k/2,I_d/2,I_d/4$. The errors are bounded by $33\delta,33\delta,40\delta$, respectively, by taking the differences of products of at most three, three and four factors of absolute value at most one. For the mixed difference the two angular kernels are bounded separately. In each angular term the factors being compared are nonnegative. Further $|M_v|,|F_v|\leq7$, $|D_v|\leq3$ and $|D_vH_v|/4\leq4\delta$, since $\int_{\R}d(x)h(x)\dd x=0$ and $|h|\leq1/2$. Finally $|(\epsilon(t)/p_t)v^2-1|\leq3\delta$. By criticality the limiting constant in \eqref{eq:local} vanishes, and $|\Lloc_1[v](t)|\leq100e^{-t/2}$. The integral over this tail is at most $200 e^{-30}$ in absolute value.

At the low-momentum end, for $t\leq-40$ and $p=p_t$, we have $v\leq p^2/2$, $\epsilon(t)\leq2$, $|F_v|\leq7p/2$, and $|C_v|,|M_v|\leq7$. On $|x|\leq-t/2$, $v(t+x)\leq p$, and off this interval $\int q_0\leq6\sqrt p$. Hence $|D_v|\leq9\sqrt p$ and $|H_v|\leq(9/2)\sqrt p$. Formula \eqref{eq:local} gives $|\Lloc_1[v](t)|\leq6 e^t$. The absolute tail integral below $-40$ is bounded by $6e^{-40}$.

\subsubsection*{Inner and outer integration rules}
We now specify the finite calculation. The inner integral is the
convolution in $x$; the outer integral is the remaining integral in $t$.
For $t\in[-40,60]$, integrate over $x>0$ and add the contributions at
$t+x$ and $t-x$. The panels are $[2^{-n},2^{-n+1}]$, $1\leq n\leq46$,
and $[i,i+1]$, $1\leq i\leq41$. The geometric refinement near zero
resolves the logarithmic kernel singularity. Each panel uses the
$24$-point Gauss--Legendre rule. The omitted intervals are bounded using
$q_0(x)\leq\log(3/x)$ for $0<x<1$ and $q_0(x)\leq3e^{-x}$ for
$x\geq42$. For each combined integrand, their absolute contributions are
at most $4\cdot2^{-46}(1+\log(3\cdot 2^{46}))$ and $12e^{-42}$,
respectively.

The quadrature error is obtained from analyticity in a complex
neighbourhood of each panel. Specifically, if the integrand is analytic
and bounded by $c_{\rm an}$ on and inside the Bernstein ellipse of parameter $2$
over a panel of length $d_0$ (the affine image of
$\{(z+z^{-1})/2:|z|=2\}$ under the map from $[-1,1]$ to the panel), the $24$-point rule has error at most
$8d_0 c_{\rm an}2^{-48}$. To see this, expand in Chebyshev polynomials.
The first $48$ terms are integrated exactly, while the remaining
coefficients are bounded by $2c_{\rm an}2^{-n}$. Both the exact integral
and the quadrature have norm $d_0$ on real continuous functions in the
supremum norm. Applying them to the remaining series gives the bound.

For the present inner integrands, including the sum over both signs of
$x$, the required complex bound is $c_{\rm an}\leq1000$.
We verify this bound directly. On each ellipse $|\Im x|\leq3/8$ and $\Re x\geq(7/8)2^{-46}$. The positive-coefficient series above give $|q_i(x)|\leq q_0(\Re x)<35$. For any complex log momentum $z$ with $|\Im z|\leq1/2$, use the principal square root in $\epsilon(z)$. We have $\Re \epsilon(z)\geq1$, $|\epsilon(z)|\geq\max(1,|p_z|)$ and $|\arg \epsilon(z)|\leq|\Im z|$. Thus $|v(z)|\leq1$, $|A_{p_{z}}|,|A_{p_{z}}K_{p_{z}}p_{z}|\leq1$, and $|p_t/(\epsilon(t)+\epsilon(t\pm x))|<2$ for real $t$ on the inner ellipses. Furthermore $|h(\pm x)|<2$. These bounds give the claimed $1000$ for each integrand. Adding all panels and both tails, the error in each of $C_v,M_v,F_v,D_v,H_v$ is below $4\cdot10^{-9}$.

For the outer integral, use unit panels covering $[-40,60]$, again with
the $24$-point rule. To bound this second quadrature error, the relevant
function is the exact density \eqref{eq:local}, before approximation of
its inner integrals. It is holomorphic for $|\Im t|<1/2$ and bounded by
$150$ in the closed strip. Here the inner integration is over real $x$. We have $|p_t/(\epsilon(t)+\epsilon(t+x))|\leq1/\cos(1/2)<2$, $|(\epsilon(t)/p_t)v(t)^2|=|p_t v(t)/(\epsilon(t)+1)|\leq1$. The remaining factors are bounded as above, and the kernels have the stated $L^1$ norms. Thus the analytic quadrature error in the outer integral is bounded by $8\cdot100\cdot150\cdot2^{-48}$. At real nodes $|C_v|,|M_v|,|F_v|\leq7$, $|D_v|\leq3$, $|H_v|\leq 3/2$. With $\lambda<1/3$, replacing the five integrations by their computed sums gives an additional pointwise error less than $9\cdot10^{-9}$. Positivity of the quadrature weights bounds its integrated contribution by $9\cdot10^{-7}$. The sum of the analytic error bounds, including all omitted tails, is less than $2\cdot10^{-6}$.

The embedded program \texttt{jansen\_hess\_certificate.py} encloses the finite weighted sum in
\begin{equation}
 [-0.000482015,-0.000482013].
\end{equation}
The program verifies the quadrature nodes by bracketing all 24 Legendre
roots with sign changes, encloses the corresponding positive weights,
and evaluates the sum with outward-rounded interval operations. Thus the
finite-sum interval includes rounding errors. Enlarging it by the
analytic tail and quadrature bounds gives
\begin{equation}
 -0.000485< \int_{\R}\Lloc_1[v](t)\dd t < -0.0004800.
\end{equation}

To turn the negative form value into an upper bound on the spectral
bottom, we also need the trial norm. Its limiting squared value is
\begin{equation}
 \int_0^\infty (1-\epsilon_p^{-1})^2\frac{\mathrm dp}{p^2}
 =2\int_0^\infty\big(\epsilon_p^{-3}-\epsilon_p^{-4}\big)\dd p
 =2-\frac{\pi}{2},
\end{equation}
as follows by integration by parts. Dominated convergence also gives
convergence of the cutoff trials in the physical $L^2$ norm. Their
Rayleigh quotients therefore converge to the ratio of the limiting form
value and this squared norm. Using \eqref{neg:cutlimit}, the variational
principle gives
$\inf\sigma(H_{(Z\alpha)_*})<-0.00111$. Restoring the energy unit gives the critical-point bound in Theorem~\ref{thm:main}.

\subsection{An admissible subcritical trial}\label{neg:sub}

For a strictly subcritical coupling we can avoid a cutoff limit by
adding a small decay exponent to the profile. Take
\begin{equation}
 (Z\alpha)_0=\frac{1006077}{1000000}<(Z\alpha)_*,\qquad
 \nu=\frac{1}{1250},\qquad
 w(t)=e^{-\nu t}\left(1-\frac1{\epsilon(t)}\right).
\end{equation}
The radial amplitude
\begin{equation}
 f_\nu(p)=\frac{w(\log p)}p
   =\frac{p^{1-\nu}}{\epsilon_p(\epsilon_p+1)}
\end{equation}
has finite kinetic energy: it is $O(p^{1-\nu})$ at small $p$
and $O(p^{-1-\nu})$ at large $p$. Hence it belongs to the
subcritical form domain, and \eqref{eq:local} can be integrated directly.
Its high-momentum part decays slowly. We therefore evaluate the leading
homogeneous contribution analytically and integrate only the finite
remaining range numerically. Write
$\varphi_\nu(t)=e^{-\nu t}$. The homogeneous density
of $\varphi_\nu$ is well-defined pointwise, even though the pure
exponential is not used as a global trial. By the Mellin formula
\eqref{eq:mellin},
\begin{equation}
 \Lloc_0[\varphi_\nu](t)=\Phi_{(Z\alpha)_0}(i\nu)e^{-2\nu t}.
\end{equation}
The transform identities apply because $0<\nu<1$.

We first bound the error made by replacing the actual high-momentum
tail with its homogeneous approximation. At $t\geq60$ put
$\delta_\nu=e^{-(1-\nu)t/2}$. On $|x|\leq t/2$, $\varphi_\nu(t+x)\leq1$ and the estimates used for \eqref{neg:test} give errors at most $e^{-t/2}$ in each individual spinor coefficient, in $w(t+x)-\varphi_\nu(t+x)$, and in the energy fraction. On the complement we may bound the absolute values of the massive and the pure massless factors by $1+e^{\nu|x|}$ after removing the factor $q_i$. Hence
\begin{equation}
 \int_{|x|>t/2} k(x)(1+e^{\nu|x|})\dd x\leq25\delta_\nu .
\end{equation}
The $C,M,F,D,H$ differences, comparing massive $w$ to massless $\varphi_\nu$, are bounded respectively by $46,46,53,32,16$ times $\delta_\nu$. Here $D,H$ themselves have mass-independent kernels. Also $\int k(x)e^{-\nu x}\dd x<8$, and the corresponding integral for $d$ is less than $4$. For example, in either integral use $|e^{-\nu x}-1|\leq\nu |x|e^{\nu |x|}$, followed by $I_k<7$ on $|x|\leq1$ and $k(x)\leq6e^{-|x|}$ elsewhere. Therefore the pure massless $M$ is bounded by $2$, $D$ by $4$, and $H$ by $2$, for $t\geq60$. Inserting the differences in \eqref{eq:local} gives
\begin{equation}
 |\Lloc_1[w](t)-\Lloc_0[\varphi_\nu](t)|\leq150\delta_\nu .
\end{equation}
The absolute error made by integrating $\Lloc_0[\varphi_\nu]$ on $[60,\infty)$ in place of $\Lloc_1[w]$ is below $3.0\cdot10^{-11}$. For $t\leq-40$, $w(t)\leq p_t^{2-\nu}/2$. When $|x|\leq -t/2$, $w(t+x)\leq p_t^{1-\nu/2}\leq\sqrt{p_t}$, and $|w|\leq1$ globally. The low-momentum bounds for \eqref{neg:test} therefore still give $|\Lloc_1[w]|\leq6e^t$.

On the retained interval $[-40,60]$, the previous quadrature scheme and
error bounds remain valid. Indeed, $|w(z)|\leq1$ for $|\Im z|\leq1/2$, since $|v(z)|\leq\min(1,|p_z|^2)$. For the kinetic integrand, $|(\epsilon(z)/p_z)w(z)^2|\leq1$ follows by taking $|p_z|\geq1$ and $|p_z|\leq1$ separately and using $(\epsilon(z)/p_z)v(z)=p_z/(\epsilon(z)+1)$.
The explicit integral on $[60,\infty)$ is
\begin{equation}
 \Phi_{(Z\alpha)_0}(i\nu)\frac{e^{-120\nu}}{2\nu}
       =0.00001617117\ldots .
\end{equation}
At $(Z\alpha)_0$, the program encloses the finite sum in
$[-0.000143075,-0.000143073]$. It also evaluates the homogeneous tail
by interval arithmetic at the same exact rational coupling. Adding this
tail and the analytic error bounds gives the following enclosure, whose
displayed endpoints have been rounded outwards:
\begin{equation}
 [-0.000128904,\,-0.000124902].
\end{equation}
For the fixed trial $f_\nu$ of \eqref{eq:regular-main}, let $u$ be given by \eqref{eq:radial-variables}.
Neither $f_\nu$ nor $u$ depends on the coupling. By
\eqref{eq:scaled-monotonicity}, the function
\begin{equation}
 Z\alpha\longmapsto
 \frac{\J_{Z\alpha}[f_\nu]}{(Z\alpha)^2}
 =\left\langle u,\frac{\mathcal A_{Z\alpha}}{(Z\alpha)^2}u\right\rangle
\end{equation}
is strictly decreasing on $(0,4/\pi)$. Since $(Z\alpha)_*<4/\pi$,
the trial gives a negative form value throughout
$[(Z\alpha)_0,(Z\alpha)_*]$. This completes part~(ii) of
Theorem~\ref{thm:main}.

\section{A certified upper bound for the coupling at zero energy}\label{zero:section}
This appendix sharpens the upper bound on the coupling at which the
ground state energy vanishes. It suffices to exhibit a single admissible trial
with negative energy at the proposed upper endpoint. No assumption about
how accurately this trial approximates an eigenfunction is needed.
In this appendix we take $Z\alpha=1.00607643590$ and use the new exponent
$\nu=171/125000=0.001368$. Both values are exact.
The trial is $f(p)=w(\log p)/p$, with the profile $w$ specified below.
It has finite kinetic energy because
$w=O(e^{(2-\nu)t})$ at $-\infty$ and
$O(e^{-\nu t})$ at $+\infty$.
\paragraph{The corrected profile and its analytic bounds.}
We retain the slowly decaying exponential used in
Appendix~\ref{neg:section} and multiply it by an explicit correction
factor. The exponent is a rational approximation to the value found
in Section~\ref{zero:numerics}. The correction allows the profile to vary
at intermediate momenta without changing its leading exponential at
infinity. We only need to verify the sign for these particular parameters.
As before, $\varphi_\nu(t)=e^{-\nu t}$. We use $0<\nu<0.002$ and set
$y_t=\log \epsilon(t)$ and
\begin{equation}
 \mathcal P_t=1+0.064/\epsilon(t)-0.006/\epsilon(t)^2-0.0233 y_t/\epsilon(t)
                   -0.0134 y_t^2/\epsilon(t),
\end{equation}
\begin{equation}
 w(t)=\varphi_\nu(t)(1-\epsilon(t)^{-1})\mathcal P_t .
\end{equation}
All estimates in this appendix apply to this specific correction factor.
We first bound the analytic continuation of the profile, as required for
the Gauss--Legendre quadrature error estimates. On the strip
$|\Im t|\leq1/2$ we use the principal branches. Since
$\Re \epsilon(t)\geq1$, $|\epsilon(t)|\geq\max(1,|p_t|)$, and
$|\arg \epsilon(t)|\leq1/2$, we have
\begin{equation}
 |y_t^n/\epsilon(t)|\leq\max_{y\geq0}(y+1/2)^ne^{-y}<1
 \quad(n=1,2).
\end{equation}
In particular $|\mathcal P_t|<1.107$. Writing $v=1-\epsilon(t)^{-1}
=p_t^2/[\epsilon(t)(\epsilon(t)+1)]$ gives $|v|\leq\min(1,|p_t|^2)$.
Also $|(\epsilon(t)/p_t)v|=|p_t/(\epsilon(t)+1)|\leq\min(1,|p_t|)$.
It follows that $|w|\leq1.107$ and $|(\epsilon(t)/p_t)w^2|<1.23$
throughout the strip.

\paragraph{Low- and high-momentum tails.}
The omitted low-momentum tail is controlled directly by the decay of the
trial. For $t\leq-50$, $|w(t)|\leq1.107e^{(2-\nu)t}$, while
$|w(t')|\leq1.107e^{t'/2}$ for every real $t'$.
The moment $\int q_0(x)e^{x/2}\,\mathrm dx=2\pi$ then bounds all five
inner integrals by $16e^{t/2}$, using $q_1\leq q_0$ and $|h|\leq1/2$.
Consequently the absolute value of the local density is bounded by
$100 e^t$ for $t\leq-50$.

At high momentum, the correction factor tends to one. Its deviation is
bounded by $|\mathcal P_t-1|<0.12e^{-t/2}$ for $t\geq0$, using
$\sup_{y\geq0}y^ne^{-y/2}=(2n/e)^n$, $n=1,2$.
For all real $t'$ both
$|A_{p_{t'}}(1-\epsilon(t')^{-1})\mathcal P_{t'}-2^{-1/2}|$ and
$|A_{p_{t'}}K_{p_{t'}}p_{t'}(1-\epsilon(t')^{-1})\mathcal P_{t'}-2^{-1/2}|$ are bounded by $3e^{-t'/2}$.
This follows directly from the previous bound for $t'\geq0$ and
from $|A_p|,|A_pK_pp|\leq1$, $|v\mathcal P|<1.107$ for $t'<0$.
For $t\geq100$, compare the actual density with the homogeneous density
of the pure exponential $\varphi_\nu$. The latter can be
integrated explicitly, so only the difference requires a tail estimate.
In each of the five convolutions, the exponential supplies the common
factor $\varphi_\nu(t)e^{-\nu x}$.
For both $\rho=\nu$ and $\rho=\nu+1/2$, use
\begin{equation}
 \int q_0(x)e^{-\rho x}\,\mathrm dx
     =\pi\tan(\pi\rho/2)/\rho<8 .
\end{equation}
Replacing $p_t/(\epsilon(t)+\epsilon(t+x))$ by $1/(1+e^x)$ contributes an absolute
error at most $2e^{-t}$, because $\epsilon_p-p\leq1$ for $p\geq0$.
Together, these bounds give errors in $C,M,F,D,H$ of at most
$64,64,100,32,16$ times $\varphi_\nu(t)e^{-t/2}$, respectively.
For example, in $C,M$ the error in the input is at most
$3\cdot16 \varphi_\nu(t)e^{-t/2}$, and the contribution from the
external coefficients $A_{p_t},A_{p_t}K_{p_t}p_t$ is bounded by
$16\varphi_\nu(t)e^{-t}$.
Both the exact and reference values of $C,M,F$ are bounded by
$18\varphi_\nu(t)$, and those of $D,H$ by
$9\varphi_\nu(t),5\varphi_\nu(t)$.
The corresponding kinetic-density error is at most $4\varphi_\nu(t)^2e^{-t/2}$.
Thus the absolute error in replacing the whole local density by its
massless pure-exponential value is bounded by $1000\varphi_\nu(t)^2e^{-t/2}$.
After integration beyond an upper endpoint $R\geq100$, the resulting
right-tail error is at most $2000e^{-R/2}$.
The homogeneous contribution itself is retained exactly as
$\Phi_{Z\alpha}(i\nu)e^{-2\nu R}/(2\nu)$, with the Mellin
factors $\mathfrak q_0(\nu),\mathfrak q_1(\nu)$ from \eqref{eq:mellin}.
Thus the slowly decaying leading term is not discarded when the numerical
integration is truncated.

\paragraph{Quadrature error on the retained intervals.}
The inner convolution integral is divided into dyadic panels near its
logarithmic singularity and unit panels further away. Take $N\geq30$
Gauss--Legendre points per dyadic panel between $2^{-56}$ and $1$, and
per unit panel up to $50$, evaluating both signs of $x$.
For $2^{-56}\leq x\leq50$, each panel's Bernstein ellipse of parameter
$2$ has $|\Im x|\leq3/8$ and $\Re x\geq(7/8)2^{-56}$.
For $x>0$, use the series
$q_0(x)=2\sum_{k\geq0} e^{-(2k+1)x}/(2k+1)$.
Expanding $q_1(x)=\cosh(x)q_0(x)-1$ gives an exponential series with
positive coefficients as well. These series imply
$|q_i(x)|\leq q_0(\Re x)<42$ on the ellipses.
Using the strip bound $|w|<1.107$, $|A_p|,|A_pK_pp|\leq1$,
$|p_t/(\epsilon(t)+\epsilon(t+x))|<2$, $|h|<2$, one may use the common
ellipse bound $1200$ for every inner integrand, including both signs.
To convert these complex bounds into a quadrature error, expand an
analytic integrand in Chebyshev polynomials on each panel. If it is
bounded by $c_{\rm an}$ on the Bernstein ellipse of parameter $2$, its coefficients
have magnitude at most $2c_{\rm an}\,2^{-k}$ for degrees $k\geq1$.
The Gauss rule integrates through degree $2N-1$ exactly, and its positive
weights sum to the panel length. Applying the integral and the quadrature
to the remaining series therefore gives an error at most
$8 c_{\rm an}\,2^{-2N}$ times the panel length. Summing over the panels bounds
the error in each of the five inner integrals by
$8\cdot50\cdot1200\cdot2^{-2N}$. The omitted intervals at zero and infinity have
absolute contributions at most $5\cdot2^{-56}[1+\log(3\cdot2^{56})]$
and $15e^{-50}$. Thus each computed inner integral has absolute
analytic error below $5\cdot10^{-13}$. For the outer quadrature we apply the same argument to the exact density,
before replacing its inner integrals by finite sums. That density is
bounded by $200$ on $|\Im t|\leq1/2$: integrate in real $x$ and use the
strip bounds above together with $\int(q_0+q_1)<7$.
The outer Gauss error on unit panels in $[-50,R]$, $100\leq R\leq140$,
is at most $8\cdot190\cdot200\cdot2^{-2N}$.
At real nodes $|C|,|M|,|F|<8$, $|D|<4$, $|H|<2$.
Consequently the error in the local density from the five inner integrals
is less than $2.4\cdot5\cdot10^{-13}$.
Because the positive outer weights sum to at most $190$, these
pointwise errors can be propagated directly to the outer integral.
The combined analytic error is less than $2.4\cdot10^{-10}$.
This accounts for truncation and quadrature; rounding in the finite
Gauss sum is treated separately by interval arithmetic.

\paragraph{Interval computation and the sign of the energy.}
The embedded certificate \path{jansen_hess_zero_certificate.py} uses
$N=32$, $R=140$. Its interval operations enclose the exact finite Gauss
sum, including rounding errors, in
\begin{equation}
 [-4.60225,-4.60165]\,10^{-8}.
\end{equation}
The homogeneous tail lies between $3.49462\cdot10^{-8}$ and
$3.49465\cdot10^{-8}$. It is positive and must therefore be included
before the sign can be decided. The program adds it to the finite sum,
then allows a conservative absolute error of $5\cdot10^{-9}$ for all
analytic errors. The resulting interval, with its displayed endpoints
rounded outwards, is
\begin{equation}
 -1.608\cdot10^{-8}<\J_{1.00607643590}[f]<-6.06\cdot10^{-9}.
\end{equation}
The entire interval is negative. Together with the existence and
uniqueness established in Appendix~\ref{sec:unique-zero}, this gives
$(Z\alpha)_{\mathrm z}<1.00607643590$.
The arithmetic uses sign brackets for the roots of $P_{32}$, interval
Gauss weights, and binary64 interval operations rounded towards the
outside. For the grid values of $\log \epsilon_p$, exact base-two reduction and
a table of 256 interval logarithms reduce the argument to $1+v$,
$0\leq v<1/256$. The degree-five Taylor polynomial on this small
interval has error below $7\cdot10^{-16}$.

\section{Existence and uniqueness of the zero}\label{sec:unique-zero}
The preceding estimates give a positive lower bound and a negative trial
energy on opposite sides of the proposed crossing. To prove that a crossing exists
and is unique, we first use the bounded kinetic normalization $\mathcal A_{Z\alpha}$.
Its dependence on $Z\alpha$ is polynomial in operator norm, so
$\mu(Z\alpha)=\inf\sigma(\mathcal A_{Z\alpha})$ is continuous.
On $(0,(Z\alpha)_*)$, \eqref{eq:scaled-monotonicity} makes
$(Z\alpha)^{-2}\mu(Z\alpha)$ strictly decreasing: for $0<(Z\alpha)_1<(Z\alpha)_2<(Z\alpha)_*$, its decrease
is at least $\int_{(Z\alpha)_1}^{(Z\alpha)_2}(2-\pi s/2)s^{-3}\dd s>0$.
Thus it can pass through zero only once. The positive lower bound at
$1.0015$ and the certified negative trial at $1.00607643590$ imply that
it does pass through zero. The resulting unique zero $(Z\alpha)_{\mathrm z}$ of $\mu$
lies in the interval \eqref{eq:zero-main}.

Kinetic normalization changes the values of the eigenvalues, so we must
still connect this zero to the spectral bottom of the physical operator.
The two strict signs transfer directly. If $\mu(Z\alpha)>0$, then
$H_{Z\alpha}\geq\mu(Z\alpha)\epsilon\geq\mu(Z\alpha)I$.
If $\mu(Z\alpha)<0$, a vector with negative $\mathcal A_{Z\alpha}$ expectation becomes an
admissible negative trial for $H_{Z\alpha}$ after multiplication by $\epsilon^{-1/2}$.

At $Z\alpha=(Z\alpha)_{\mathrm z}$, the form $H_{Z\alpha}$ is nonnegative. To show that its
spectral bottom is exactly zero, rather than strictly positive, we also
use the subcritical coercivity estimate \cite{BSS,JA}:
\begin{equation}
 H_{Z\alpha}\geq a_{Z\alpha} \epsilon-b_{Z\alpha}I,\qquad a_{Z\alpha}>0,\quad b_{Z\alpha}\geq0.
\end{equation}
Write $a=a_{Z\alpha}$ and $b=b_{Z\alpha}$ at this coupling.
If $H_{Z\alpha}\geq\delta I$ for some $\delta>0$, multiplying the
preceding bound by $\delta$ and this last bound by $b$ gives
$(b+\delta)H_{Z\alpha}\geq a\delta\epsilon$. Thus
$\mu(Z\alpha)\geq a\delta/(b+\delta)>0$, a contradiction.
Hence $\inf\sigma(H_{(Z\alpha)_{\mathrm z}})=0$.

The crossing is a discrete bound-state energy. Indeed, for $Z\alpha<(Z\alpha)_*$
the essential spectrum begins at the free-particle rest energy: it is
$[1,\infty)$ in the scaled units \cite[Theorem~I.3]{JA}.
Zero is therefore an isolated eigenvalue of finite multiplicity.
The dilation in \eqref{eq:operator} changes the energy scale by a
positive mass-dependent factor, and hence makes the crossing coupling
$(Z\alpha)_{\mathrm z}$ independent of $m>0$.
This proves part~(iii) of Theorem~\ref{thm:main}.
Finally, Lemma~\ref{lem:quadratic} excludes all higher angular momenta:
only the two $j=1/2$ parities can contribute to this first zero.


\begin{thebibliography}{9}
\raggedright
\bibitem{Hess86}
B.~A.~Hess,
Relativistic electronic-structure calculations employing a two-component
no-pair formalism with external-field projection operators,
\emph{Phys. Rev. A} \textbf{33} (1986), 3742--3748.
\href{https://doi.org/10.1103/PhysRevA.33.3742}
{doi:10.1103/PhysRevA.33.3742}.

\bibitem{JH89}
G.~Jansen and B.~A.~Hess,
Revision of the Douglas--Kroll transformation,
\emph{Phys. Rev. A} \textbf{39} (1989), 6016--6017.
\href{https://doi.org/10.1103/PhysRevA.39.6016}
{doi:10.1103/PhysRevA.39.6016}.

\bibitem{RW04}
M.~Reiher and A.~Wolf,
Exact decoupling of the Dirac Hamiltonian. II. The generalized
Douglas--Kroll--Hess transformation up to arbitrary order,
\emph{J. Chem. Phys.} \textbf{121} (2004), 10945--10956.
\href{https://doi.org/10.1063/1.1818681}{doi:10.1063/1.1818681}.

\bibitem{vW09}
C.~van W\"ullen,
On the eigenfunctions of the Douglas--Kroll operator,
\emph{Chem. Phys.} \textbf{356} (2009), 199--204.
\href{https://doi.org/10.1016/j.chemphys.2008.10.018}
{doi:10.1016/j.chemphys.2008.10.018}.

\bibitem{BSS}
R.~Brummelhuis, H.~Siedentop and E.~Stockmeyer,
The ground state energy of relativistic one-electron atoms according to
Jansen and He\ss,
\emph{Doc. Math.} \textbf{7} (2002), 167--182.
\href{https://doi.org/10.4171/DM/122}{doi:10.4171/DM/122}.

\bibitem{IJ}
A.~Iantchenko and D.~H.~Jakuba\ss a-Amundsen,
On the positivity of the Jansen--He\ss\ operator for arbitrary mass,
\emph{Ann. Henri Poincar\'e} \textbf{4} (2003), 1083--1099.
\href{https://doi.org/10.1007/s00023-003-0156-2}
{doi:10.1007/s00023-003-0156-2}.

\bibitem{JA}
D.~H.~Jakuba\ss a-Amundsen,
\emph{Spectral Theory of the Atomic Dirac Operator in the No-Pair Formalism},
Dissertation, Ludwig-Maximilians-Universit\"at M\"unchen, 2004.
\href{https://doi.org/10.5282/edoc.2382}{doi:10.5282/edoc.2382}.
\end{thebibliography}
\end{document}